\documentclass[reprint,amsmath,amssymb,aps,nofootinbib,noeprint]{revtex4-2}

\usepackage{epsfig}
\usepackage{verbatim}
\usepackage{epstopdf}
\usepackage{graphicx}
\usepackage{aas_macros}
\usepackage{epsf}
\usepackage{amsmath}
\usepackage{xcolor}
\usepackage{tikz}
\usepackage{enumitem}
\usepackage{adjustbox}
\usepackage{threeparttable}
\usepackage{ragged2e}
\usepackage{MnSymbol}
\usepackage{mathrsfs}
\usepackage{tabularray}
\usepackage{tabularx}
\usepackage{multirow}
\usepackage{booktabs}
\usepackage{rotating}

\definecolor{darkgreen}{rgb}{0.0,0.5,0.0}
\usepackage[colorlinks,citecolor=darkgreen]{hyperref}
\newcommand{\TblNote}[1]{\par\smallskip{\footnotesize\justifying\noindent #1\par}}%
\usepackage[leftmargin=0pt,rightmargin=0pt,skipabove=2pt,skipbelow=2pt,innerleftmargin=5pt,innerrightmargin=5pt,innertopmargin=5pt,innerbottommargin=5pt,linewidth=0pt,innerlinewidth=0pt,middlelinewidth=0pt,outerlinewidth=0pt,roundcorner=0pt]{mdframed}

\newcommand{\ie}{\emph{i.e.} }
\newcommand{\eg}{\emph{e.g.,} }

\newcommand{\be}{\begin{equation}}
\newcommand{\ee}{\end{equation}}
\newcommand{\bea}{\begin{equation*}}
\newcommand{\eea}{\end{equation*}}
\newcommand{\beqr}{\begin{eqnarray} \nonumber}
\newcommand{\eeqr}{\end{eqnarray}}
\newcommand{\beqrb}{\begin{eqnarray}}
\newcommand{\eeqrb}{\nonumber \end{eqnarray}}

\newcommand{\cm}{\mbox{ cm}}

\newcommand{\se}{\mbox{ s}}

\newcommand{\km}{\mbox{ km}}
\newcommand{\pc}{\mbox{ pc}}
\newcommand{\kpc}{\mbox{ kpc}}

\newcommand{\GeV}{\mbox{ GeV}}

\newcommand{\mynewcommand}[2]{\ifdefined #1 \else \newcommand{#1}{#2} \fi}

\mynewcommand{\apj}{ApJ}     % Astrophysical Journal
\mynewcommand{\apjl}{ApJL}     % Astrophysical Journal
\mynewcommand{\apjs}{ApJS}    % Astrophysical Journal, Supplement
\mynewcommand{\aap}{A\&A}    % Astronomy and Astrophysics
\mynewcommand{\nat}{Nature}  % Nature

\newcommand{\dgr}{^{\circ}}

\newcommand{\dgrdot}{{\overset{^\circ}{.}}}

\newlength{\MapGeV}
\newcommand{\MapLabelX}{85.1}\newcommand{\MapLabelY}{78.0}\newcommand{\MapLabelFont}{\footnotesize}%
\definecolor{MapBlue}{rgb}{0,0.3,1}\definecolor{MapRed}{rgb}{0.85,0,0}\definecolor{MapBlack}{rgb}{0,0,0}
\newcommand{\MapTwoLabel}{\rotatebox{90}{\scriptsize $Z_l=2$}}\newcommand{\MapTwoX}{92.6}\newcommand{\MapTwoY}{81.5}
\newcommand{\MapRedLabel}{{\scriptsize $72\GeV$ triad}}\newcommand{\MapRedX}{74}\newcommand{\MapRedY}{71}
\newcommand{\MapTriLabel}{\rotatebox{90}{\scriptsize triads}}\newcommand{\MapTriX}{93.2}\newcommand{\MapTriY}{80.5}
\newcommand{\MapExtraLabels}{\node[anchor=east, font=\MapLabelFont, inner sep=0pt, text=MapBlue, xshift={(\MapTwoX-102.15)*\MapGeV}, yshift={(\MapTwoY-101.11)*\MapGeV}] at (img.north east) {\MapTwoLabel};\node[anchor=west, font=\MapLabelFont, inner sep=0pt, text=MapRed, xshift={(\MapRedX-102.15)*\MapGeV}, yshift={(\MapRedY-101.11)*\MapGeV}] at (img.north east) {\MapRedLabel};\node[anchor=west, font=\MapLabelFont, inner sep=0pt, text=MapBlack, xshift={(\MapTriX-102.15)*\MapGeV}, yshift={(\MapTriY-101.11)*\MapGeV}] at (img.north east) {\MapTriLabel};}
\newcommand{\MapPanel}[5]{\begin{tikzpicture}\node[anchor=south west, inner sep=0pt] (img) at (0,0) {\includegraphics[width=#1\textwidth]{#2}};\node[align=center, font=\MapLabelFont, inner sep=0pt, xshift={(\MapLabelX+(#3)-102.15)*\MapGeV}, yshift={(\MapLabelY+(#4)-101.11)*\MapGeV}] at (img.north east) {#5};\MapExtraLabels\end{tikzpicture}}
\newcommand{\RowLabelFont}{\large}\newlength{\RowLabelDX}\newlength{\RowLabelDY}
\newcommand{\MapPanelRow}[6]{\begin{tikzpicture}\node[anchor=south west, inner sep=0pt] (img) at (0,0) {\includegraphics[width=#1\textwidth]{#2}};\node[align=center, font=\MapLabelFont, inner sep=0pt, xshift={(\MapLabelX+(#3)-102.15)*\MapGeV}, yshift={(\MapLabelY+(#4)-101.11)*\MapGeV}] at (img.north east) {#5};\node[overlay, anchor=north west, inner sep=0pt, font=\RowLabelFont, text=blue, xshift=\RowLabelDX, yshift=\RowLabelDY] at (img.north west) {#6};\MapExtraLabels\end{tikzpicture}}
\definecolor{ProfileBlue}{rgb}{0.25,0.1,1.}%
\newcommand{\ProfileLabelFont}{\footnotesize}\newcommand{\ProfileLabelX}{0.0}\newcommand{\ProfileLabelY}{0.04}%
\newcommand{\ProfilePanel}[2]{\begin{tikzpicture}\node[anchor=south west, inner sep=0pt] (img) at (0,0) {\includegraphics[width=\columnwidth,trim={0.35cm 0cm 0.2cm 0cm},clip]{#1}};\node[anchor=north west, inner sep=0pt, font=\ProfileLabelFont, text=ProfileBlue] at ([xshift=\ProfileLabelX\columnwidth, yshift=-\ProfileLabelY\columnwidth]img.north west) {#2};\end{tikzpicture}}

\newcommand{\SAll}{{\texttt{S}}}%
\newcommand{\SJ}{{\texttt{J}}}%
\newcommand{\SCT}{\ensuremath{\mathtt{S}_{3}}}%
\newcommand{\SCTb}{\ensuremath{\mathtt{S}_{3\mathtt{b}}}}%
\newcommand{\SCW}{\ensuremath{\mathtt{C}_{\mathtt{W}}}}%
\newcommand{\SMW}{\ensuremath{\mathtt{M}_{\mathtt{W}}}}%

\newcommand{\G}{{\texttt{G}}}
\newcommand{\Gbar}{{\smash{\texttt{\=G}}}}

\setcitestyle{super}

\makeatletter
\def\@hangfrom@section#1#2#3{\@hangfrom{#1#2}#3}
\def\@hangfroms@section#1#2{#1#2}
\makeatother

\begin{document}

\title{Galactic-center counterpart of galaxy-cluster $\sim70$ GeV WIMP annihilation lines}

\author{Uri Keshet}
\address{
    Physics Department, Ben-Gurion University of the Negev, POB 653, Be'er-Sheva 84105, Israel
}
\email{keshet.uri@gmail.com}

\begin{abstract}
\begin{mdframed}[backgroundcolor=black!5]
Self- and cross-annihilation lines consistent with $69.7^{+0.4}_{-1.0}$ and $74.5^{+1.1}_{-0.6}$ GeV weakly interacting massive particles (WIMPs) were reported as three $\{\gamma\gamma,\gamma Z,\gamma h\}$ triads in distant \emph{Fermi}-LAT galaxy clusters ($4.0\sigma$ trial-corrected), forming a nonad containing the $43.2$ GeV line reported in three nearby clusters ($2.7$--$4.3\sigma$); the combined significance exceeds $5\sigma$.
For these fixed masses, $16.3$-year LAT data around the Galactic center (GC) are dominated by the $72.1$ GeV ($2.3\sigma$) cross-annihilation triad of a $1.9\sigma$ nonad, reaching $4.4\sigma$ and $4.6\sigma$ ($5.9\sigma$ and $6.1\sigma$) combined with distant (and also nearby) clusters.
Even a blind scan of the GC picks, albeit at low significance, the same three strongest triads as in stacked clusters, led by a $71.4_{-0.4}^{+0.9}$ GeV triad ($0.9\sigma$), and a $\{69.4_{-1.5}^{+2.1},73.7_{-3.1}^{+0.7}\}$ GeV nonad ($0.7\sigma$).
The 72.1 GeV triad excess in a disk around the GC grows with radius to $\sim4^\circ$, remains level to $\sim10^\circ$ before declining, and fades as the disk moves off the GC, both favoring an NFW-like halo. The excess tops all equal-photon control regions tiling the rest of the sky ($2.5\sigma$ against sky systematics; specific to the predicted lines), strengthens with the Galactic plane masked, gives consistent cross sections in annuli out to $\sim25^\circ$, and persists when the central degrees or cataloged sources are masked and under pipeline variations.
A joint GC and cluster fit gives $69.7^{+0.5}_{-0.6}$ and $74.2^{+0.7}_{-0.5}$ GeV WIMP masses.
For smooth nominal NFW halos, the $p$-wave $\gamma\gamma$ intrinsic cross section in the GC is $\sim10^{-21}$ cm$^3$ s$^{-1}$ for a single Majorana species, $\sim300$ ($d$-wave: $\sim10$; $f$-wave: $\sim1$) times smaller than in clusters.
\end{mdframed}
\end{abstract}

\maketitle

\section{Introduction}

Two studies independently found \emph{Fermi} Large Area Telescope (LAT) lines consistent with the self- and cross-annihilation of $69$--$70$ and $74$--$75\GeV$ weakly interacting massive particles (WIMPs), in the form of three line triads of equally spaced annihilated mean masses $\overline{m}_\chi$, each consisting of $\gamma\gamma$, $\gamma Z$ and $\gamma h$ channels, altogether forming a line nonad.
The first study \cite{Keshet26Corr} (denoted \SCW) cross-correlated LAT photons with an eROSITA X-ray map of the western hemisphere, thus integrating over a galaxy-cluster distribution expected to peak at redshift $z\simeq0.03$.
The second \cite{Keshet26Stack} (denoted \SAll) stacked LAT data over 23,343 cataloged clusters in their rest frames.
A joint analysis (denoted \SJ; after masking the \SAll\ clusters in \SCW) favored ($4.0\sigma$; all $\sigma$ values are trial-corrected) $69.1_{-0.6}^{+1.0}$ and $74.9_{-1.2}^{+0.8}$ GeV WIMP masses.

The $\gamma Z$ channel of the $\sim72\GeV$ cross-annihilation triad (denoted $T_{72}$) coincides with the $43.2\GeV$ line (denoted $L_{43}$) reported \cite{FanEtAl26} by stacking (denoted \SCT) the three nearby Virgo, Fornax and Ophiuchus clusters ($4.3\sigma$); stacking under alternative assumptions\cite{Profumo26} (denoted \SCTb) found the line weaker  ($2.7\sigma$).
Combining \SJ\ and $L_{43}$ (in the Fisher\cite{Fisher25} method; henceforth),
the nonad reaches $6.1\sigma$ with \SCT\ ($5.1\sigma$ with \SCTb), and the best-fit model favors $69.7^{+0.4}_{-1.0}$ and $74.5^{+1.1}_{-0.6}$ GeV WIMPs, with a well-constrained $72.1_{-0.3}^{+0.2}\GeV$ mean.

The cluster signal is nominally interpreted as $p$-wave annihilation: the lowest velocity correction consistent\cite{Keshet26Corr} with cosmic microwave background limits on velocity-independent ($s$-wave) annihilation.
The effective cross section is then $\overline{\sigma v}_p\beta^2$, where $\beta$ is the line-of-sight velocity dispersion of the dark matter (DM) in speed-of-light $c$ units.
The intrinsic cross section $\overline{\sigma v}_p$ is measured only under assumptions on the WIMP composition and distribution and on the distributions of the baryons, their velocity dispersion, and their observable signals.

Thus, \SCW\ used a dimensionless ignorance factor $D_{\textrm{X}}$ to correct $\overline{\sigma v}_p$ from its value for DM composed of a single Majorana species that smoothly traces the soft X-ray intracluster medium with a nominal $\beta^2=10^{-5}$.
The inferred $\Sigma_0\equiv \overline{\sigma v}_{p,\gamma\gamma}/D_{\textrm{X}}=(11\pm9)\times 10^{-19}\mbox{ cm}^3\mbox{ s}^{-1}$ (in the partly blended $\gamma\gamma$ channels; for the modeled redshift distribution)
is corrected only for pipeline and point spread function (PSF) losses.
The absence of the spectral features, in particular $T_{72}$, from the ambient (high-latitude, not correlated with X-rays) spectrum implies $D_{\textrm{X}}\lesssim5\times10^{-3}$ at 95\% confidence for Navarro--Frenk--White\cite{NFW97} (NFW) or Einasto\cite{Einasto65} Galactic halos.

The stacking analysis utilized the cataloged masses and redshifts of the clusters, so the ignorance factor $D_{\textrm{S}}\simeq(4$--$6)\,D_{\textrm{X}}$ of \SAll\ and \SJ\ pertains to a single Majorana species that instead smoothly traces the NFW total mass of each cluster, with its $\beta^2$ inferred from the isotropic Jeans equation.
The resulting $\Sigma_0=\overline{\sigma v}_{p,\gamma\gamma}/D_{\textrm{S}}=(2.7\pm1.0)\times10^{-19}\mbox{ cm}^3\mbox{ s}^{-1}$, corrected for pipeline and PSF losses, would be $\sim1.6$ times higher for cored cluster halos.
The ambient-spectrum halo limit on $\overline{\sigma v}_{p,\gamma\gamma}$ thus imposes a $D_{\textrm{S}}\lesssim2\times10^{-2}$ upper limit.

The Galactic center (GC) offers a complementary and more robust test: its distance and DM density and velocity distributions are better constrained than in cluster samples, and no redshift correction is needed.
Assuming $p$-wave annihilation, the GC constrains the loss-corrected $\Sigma_0\equiv\overline{\sigma v}_{p,\gamma\gamma}/D$, with an ignorance factor $D$ nominally defined as unity for DM composed of a single Majorana species smoothly tracing a Galactic NFW halo.
Detection of GC emission would then verify the cluster signal, constrain $\overline{\sigma v}_{p}$, measure the ratios $D_{\textrm{X}}/D$ and $D_{\textrm{S}}/D$, and test the $p$-wave assumption.
GC emission at the smooth-halo $p$-wave amplitude extrapolated from clusters was already ruled out by factors of $\sim70$--$300$ by the ambient spectrum\cite{Keshet26Corr} and $\sim 4$ times deeper by the 14-year \emph{Fermi}-LAT GC line search\cite{FosterEtAl23}.

Here we analyze disks and annuli about the GC,
testing $T_{72}$ and nonads containing it, such as the \SJ\ $\{69.7,74.4\}\GeV$ nonad, at their a priori fixed masses,
scanning blindly for lines, triads and nonads, and measuring $\Sigma_0$ for several halo models.
After outlining our methods in \S\ref{sec:method} and the results in \S\ref{sec:results}, we analyze the properties of the GC spectral features in \S\ref{sec:tests}, use them to improve the two-species WIMP model in \S\ref{sec:model}, and summarize in \S\ref{sec:summary}.

Previous GC line searches\cite{AckermannEtAl15Lines, FosterEtAl23, DelaTorreLuqueEtAl24, GilibertiEtAl25} focused on single lines rather than triads (but see Refs.~\citenum{SuFinkbeiner12, DelaTorreLuqueEtAl24}) or nonads, finding no significant feature.
Indeed, the lines we find here are faint and consistent with these null results,
whereas some searches \cite{FosterEtAl23, GilibertiEtAl25} do show weak excess emission near our lines.
A continuum GeV excess from the GC\cite{CaloreEtAl15, DaylanEtAl16, AckermannEtAl17GC, DiMauro21} may be associated with the $70$ and $74\GeV$ WIMPs\cite{Keshet26Corr}.
Like our spectral features, this excess is centered on the GC with a cuspy profile extending to $\sim10^\circ$; the $Z$ and $h$ decays implied by our lines account for a few percent of it.

\section{Data and method}
\label{sec:method}

The data, spectral reduction, and matched filters are based on those of the correlation\cite{Keshet26Corr} and stacking\cite{Keshet26Stack} analyses, so here we focus on the differences.
We thus only briefly describe the LAT data, spectral detrending, and line matched filters (\S\ref{subsec:data}), triads, nonads, their composite filters, and blind scans (\S\ref{subsec:blind}), fixed-mass tests (\S\ref{subsec:fixedmass}), and the statistics calibration and detrending losses (\S\ref{subsec:nulls}), before discussing the choice of GC region of interest (ROI) and control regions (\S\ref{subsec:regions}).

\subsection{Data, detrending and line matched filters}
\label{subsec:data}

We use \emph{Fermi}-LAT P8R3 ULTRACLEANVETO events from mission weeks 9--859 (16.3 years), with zenith angles below $90^\circ$, binned on a HEALPix \cite{GorskiEtAl05} grid of order 10.
As in the cross-correlation analysis, energies between 1 and 200 GeV are divided into 256 logarithmic bins (native bins) of fractional width $s_0\simeq 2.1\%$.

The smooth continuum $I$ of the brightness $\epsilon I_\epsilon=I+\delta I$, with $\epsilon$ the photon energy and $I_\epsilon$ the specific brightness, is removed in two steps, as in the cluster analyses.
First, non-parametric Gaussian-process regression (GPR) models the spectrum, up to Poisson noise, as the exponential of a cubic $\ln(\epsilon)$ polynomial, fitted over the full spectrum, times a smooth Gaussian random field of a nominal 0.27-decade correlation length.
Second, a linear $\ln(\epsilon)$ fit over the 3--100 GeV spectral range of interest removes the remaining trend of the residuals, leaving the detrended spectrum $\delta I$.

GPR first sets the random-field variance (termed the amplitude) to maximize the marginal likelihood, \ie the probability of the observed spectrum averaged over all random fields of that amplitude.
GPR then estimates the continuum as the exponentiated cubic times the field most probable given the spectrum, its Poisson noise, and the amplitude.
Regions in which the amplitude becomes exceedingly small, \eg due to strong Poisson noise, are identified as stiff.
Such stiffness, absent in large cluster samples, arises here in regions of insufficient photons.

The exponentiated cubic leaves a nearly universal $\sim 1+0.01\,(u+2.6)\,T_6(0.38u)$ residual factor, where $T_6$ is the sixth Chebyshev polynomial and $u\equiv\ln(\epsilon/14\GeV)$.
This residual is removed by the GPR except in stiff regions.
Stiff regions are therefore modeled by the exponential of an eighth-order polynomial in $\ln \epsilon$, the lowest order that reduces this residual to the level GPR leaves in non-stiff regions, without biasing injected lines upward.

Spectral apertures based on the LAT instrument response function (IRF) assign each spectral line a local Z-score $Z_l$, given by the matched filter output in units of its undetrended error, as in the cluster analyses, minus its null mean.
This normalization, fixed directly by the photon statistics independent of detrending details or variants, keeps $Z_l$ proportional to the measured line brightness and additive over a line complex, and is conservative, as detrending can only narrow the $Z_l$ null distribution; the text supplements $Z_l$ with calibrated global $Z_g$, whereas figures show Poisson noise after detrending.

Detrending is nominally channel-masked, to avoid absorbing a tested line: the initial cubic fit and GPR amplitude (or eighth-order polynomial, if stiff) are unchanged, but energies within $\pm5\%$ of each line of the tested statistic get no subsequent GPR or linear-fit weights.
To offset null-distribution broadening by such masking, each channel-masked statistic is rescaled, in data and Monte Carlo alike, such that its detrended null standard deviation equals that of its channel-unmasked counterpart.
This detrending-dependent scaling has no effect on fixed-mass $Z_g$, and only lowers $Z_l$ conservatively without favoring noisy parts of blind scans.

\subsection{Triads, nonads, and blind scans}
\label{subsec:blind}

The three lines (channels) of a triad arise from WIMP annihilation into a standard-model boson $\varphi\in\{\gamma,Z,h\}$ of mass $m_\varphi$ and a photon of energy
\begin{equation}\label{eq:eps}
\epsilon=\overline{m}_\chi c^2\left[1-\left(\frac{m_\varphi}{2\overline{m}_\chi}\right)^2\right]\,,
\end{equation}
fixed by energy and momentum conservation.
Co-adding the $Z$-scores of its three channels gives the local $Z$-score of a triad, $Z_l=(Z_{\gamma\gamma}+Z_{\gamma Z}+Z_{\gamma h})/\smash{\sqrt3}$.

A nonad of two WIMPs of masses $m_1<m_2$ includes two self-annihilation triads $\overline{m}_\chi\in\{m_1,m_2\}$ and an intermediate, cross-annihilation triad $\overline{m}_\chi=(m_1+m_2)/2$.
A nonad $Z_l$ is inferred from a single matched filter whose template sums the nine line profiles, assumed equally bright, so each photon is counted once even for overlapping profiles among $\gamma\gamma$ or $\gamma Z$ channels \cite{Keshet26Stack}.
A value attributed to a spectral feature (like $T_{72}$) refers to its $Z_l$.

Blind scans keep lines within $5$--$95$ GeV, avoiding the edges of the $3$--$100$ GeV linear fit.
This narrower range, where the IRF is fairly constant, also avoids higher energies where photon statistics become poor, and low energies below 5 GeV where detrending residuals mildly exceed Poisson noise (Appendix~\ref{app:ctrl}) and systematic errors dominate LAT line fits along the Galactic plane\cite{AckermannEtAl15Lines}.
As in the cluster analyses, lines are scanned in $0.2\%$ steps, triads in $0.1\%$ steps of $\overline{m}_\chi$, and nonads on a $0.5\%$ grid of $m_1$ and $m_2$, and nonad maxima are restricted to $m_2>1.04\,m_1$, to keep the outer triads apart.

Maxima at the edges of a scan may peak outside it, so only interior maxima are kept.
Each is assigned a generally asymmetric $\Delta Z_l^2=1$ (within $Z_l>0$) likelihood interval in scanned $\epsilon$ or $\overline{m}_\chi$ (for nonads, in each mass, with the other mass re-optimized); such bounds reflect the likelihood geometry rather than Gaussian uncertainties.

Distinct maxima are identified iteratively, each the strongest remaining $Z_l$ maximum whose fractional half-width $f$
exclusion window overlaps no window of an earlier, stronger feature.
We nominally use $f=0.1$ for lines, $0.015$ for triads, and $0.05$ for nonads, also probing close lines at $f=0.03$ and triads at $f=0.01$, as in the stacking analysis.

\subsection{Fixed-mass tests}
\label{subsec:fixedmass}

Fixed-mass tests take a priori energies or masses from the cluster analyses, thus avoiding the multiple trials of blind scans.
The nominal statistic is the $T_{72}$ triad of mean mass $72.05\GeV$, with $\{72.1, 43.2, 17.7\}$ GeV channels.
We also test $L_{43}$ alone and its companions (denoted $C_{72}$, \ie the $\gamma\gamma$ and $\gamma h$ channels) in $T_{72}$.

The nonad $N_{72}$ holds $T_{72}$ as its intermediate triad and scans its only free mass.
The \SJ\ nonad is the $\{69.7, 74.4\}$ GeV maximum of $N_{72}$ in \SJ, tested here at its fixed masses.
Also tested is the $\{69.8, 74.5\}$ GeV blind nonad of \SAll.
The two-species model combining all cluster data\cite{Keshet26Stack}
has best-fit 69.7 and 74.5 GeV WIMP masses; the corresponding, so-called model nonad differs slightly from the \SJ\ nonad.

Several models are considered (see Appendix~\ref{app:halos}), nominally $p$-wave annihilation in an NFW halo with a $150\km\se^{-1}$ line-of-sight velocity dispersion\cite{ChoquetteEtAl16}.
The expected $Z_l$ of a statistic is its response to an injected model signal of equal channel brightness, nominally a 72.1 GeV triad whose brightness reproduces the observed $T_{72}$.

\subsection{Significance calibration and detrending losses}
\label{subsec:nulls}

The significance of each statistic in each region is Monte-Carlo calibrated.
For each tested spectral feature in each region,
Poisson counts are drawn
about the local continuum $I$ estimated with the feature's own lines channel-masked, and pass through the same pipeline as the data, with the cubic and GPR amplitude (or stiff alternative) fitted to the data.

For a statistic combining several features, such as the maximum of a blind scan over its spectral shifts, each realization is a single random photon sample, from which each feature keeps photons Poisson-distributed about its own continuum.
All quoted $p$-values rest on at least ten exceeding realizations, and $\sigma$ notations pertain to their $Z_g$ one-sided Gaussian equivalents.

Detrending and channel-masking are applied to data and realizations alike, so the $p$-values correctly measure false alarms.
Detrending, however, lowers the significance of a real signal; mocks (see Appendix~\ref{app:injection}) indicate that $T_{72}$ (the \SJ\ nonad) loses multiplicative factors $\sim1.6$ ($\sim2.2$) in $Z_l$ and $\sim1.3$ ($\sim1.5$) in $Z_g$.
As in the cluster studies, only $\Sigma_0$ is corrected for these losses, but see \S\ref{sec:summary}.

\subsection{Regions of interest and controls}
\label{subsec:regions}

We analyze disks and annuli centered on the GC, focusing on primary disks of radii in the range $0\smash{\dgrdot}1$--$25\smash{\dgrdot}6$, in factor two increments, and the disjoint annuli between them. The optimal radius depends on the unknown profile of the signal.
For lines near 70 GeV, the optimal window grows\cite{SerpicoZaharijas08} from $\sim1\smash{\dgrdot}5$ for a Moore profile\cite{MooreEtAl99} to $\sim15^\circ$ for NFW and $\sim30^\circ$ for a cored halo.
The generalized NFW (gNFW) profile of the GeV excess\cite{DiMauro21}, with an inner slope between those of NFW and Moore profiles, favors the inner few degrees, whereas a $p$-wave line may have a flatter profile if the velocity dispersion declines inward, favoring larger disks.

Small disks are disfavored within the $1\smash{\dgrdot}6$ ($\sim230\pc$) radius of the nuclear stellar disk\cite{LaunhardtEtAl02}, where stars dominate the mass, leaving the DM profile poorly constrained.
Disks in the central degrees also harbor bright and confused sources\cite{AbdollahiEtAl20,FGL4DR4} and a GeV-excess spectrum that falls steeply \cite{HoriuchiEtAl16} above $\sim10\GeV$, near the $\gamma h$ line of $T_{72}$.
At large radii, the GeV excess is detected out to at least $10^\circ$ from the GC\cite{CaloreEtAl15,DiMauro21}, but its radial profile beyond the innermost few degrees depends on the background model\cite{HoriuchiEtAl16}.
The primary $12\smash{\dgrdot}8$ disk is too large, as it already harbors the Ophiuchus cluster ($\sim9\smash{\dgrdot}3$ from the GC) and, as shown below, includes Galactic-plane regions typically masked in such studies and leaves an insufficient number of control regions (henceforth controls).
The above considerations prefer the $3\smash{\dgrdot}2$ and $6\smash{\dgrdot}4$ primary disks.

Controls are regions beyond $10\dgr$ from the GC, similar in properties to the GC ROI and passed through the same pipeline, gauging the viability of any GC signal.
Each nominal control is selected with the exact same number of unmasked $3$--$100\GeV$ photons as the GC ROI.
The controls tile the sky between Galactic latitude boundaries $b_j$, each such row divided into regions at longitudinal boundaries $l_{j,k}$ (with $l_{j,0}=0$).
Boundaries are fixed by requiring disk-like controls, namely minimizing the largest ratio of a control's perimeter to the square root of its area (ignoring, for simplicity, catalog-source mask holes) in each row, starting from the plane row $b_1=-b_{-1}$ and stopping when fewer photons than in the ROI remain poleward; the polar caps jointly contribute a $|b|<b_{\mbox{\tiny max}}$ control if sufficient photons remain.

The number of controls and the fraction of stiff ones depend on the choice of GC ROI.
The $6\smash{\dgrdot}4$ disk has 28 controls, only one of them stiff.
Smaller disks have more controls, but with fewer photons, Poisson noise renders more of them stiff: 28 of the 64 controls for the $3\smash{\dgrdot}2$ disk.
Larger disks have fewer controls: only 12 for the $12\smash{\dgrdot}8$ disk (none of them stiff), insufficient for $Z_g\gtrsim 1.4$ significance.
The controls thus single out $6\smash{\dgrdot}4$ as the optimal radius among the primary disks.

For the above reasons, we adopt the $6\smash{\dgrdot}4$ GC disk as the nominal ROI (denoted \G), but regard radii of $1\smash{\dgrdot}6$--$10^\circ$ as viable.
A corresponding anticenter disk \Gbar\ centered on $\{l,b\}=\{180\dgr,0\dgr\}$ is added as a neutral control, with the $15\smash{\dgrdot}7$ radius at which it holds as many 3--100 GeV photons as \G.
Photons within $2^\circ$ from Ophiuchus, masked in all GC disks and annuli to keep the analysis independent of \SCT, have no effect on \G.

Two additional spatial masks are considered.
The first is the Galactic-plane mask of LAT line searches\cite{AckermannEtAl13,AckermannEtAl15Lines}, excluding Galactic latitudes $|b|<5^\circ$ for longitudes $>6\dgr$ from the prime meridian, applied here when quantifying the properties (cross sections, radial profiles) of the signal.
The second masks all 4FGL-DR4 sources\cite{AbdollahiEtAl20,FGL4DR4} at radii $0\smash{\dgrdot}15$ (the $68\%$ containment radius of the LAT at $\sim10\GeV$), $0\smash{\dgrdot}3$, or the conservative (as in the stacking analysis) $0\smash{\dgrdot}5$, to test if the signal may be due to point sources; photons within $0\smash{\dgrdot}3$ of the GC are retained when studying the cusp.

\section{Results}
\label{sec:results}

We first present the detrended spectrum
and its blind scans (\S\ref{subsec:spectra}),
and only then use previous cluster results as prior information fixing the WIMP masses (\S\ref{subsec:fixedresults}).
All results are for \G\ unless stated otherwise.

\subsection{Detrended spectrum and blind scans}
\label{subsec:spectra}

\begin{figure}[h!]
\centering
\includegraphics[width=\columnwidth,trim={0.15cm 1.1cm 0.25cm 0.1cm},clip]{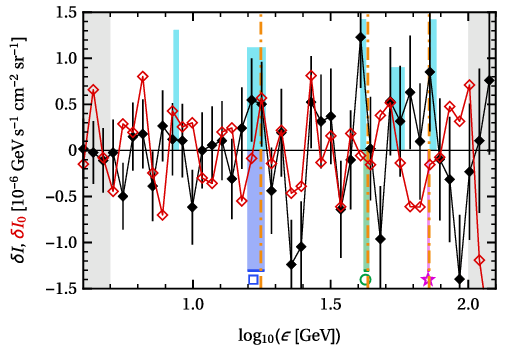}\\
\includegraphics[width=\columnwidth,trim={0.15cm 0.2cm 0.25cm 0.1cm},clip]{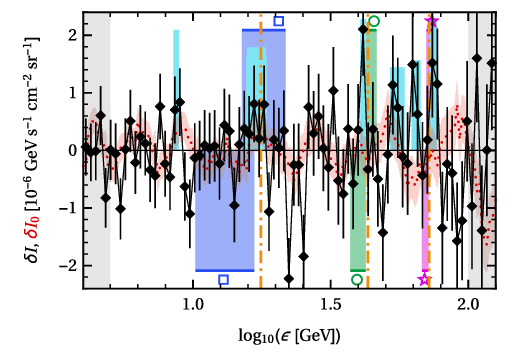}
\caption{Detrended spectrum $\delta I$ of \G\ (filled black diamonds)
in low ($s\simeq 4s_0\simeq 8.4\%$; $f=0.1$ line exclusion; top panel) or medium ($s\simeq 2s_0\simeq 4.2\%$; $f=0.03$; bottom panel) spectral resolution, compared with the control $\delta I_0$ (open red diamonds, top; running mean over eight native bins, dotted with shaded $\pm1$ standard deviation band, bottom).
The native-resolution matched-filter $Z_l>1$ lines (cyan bars of height $\propto Z_l$ over $\Delta Z_l^2=1$ intervals), triad (negative bars in top panel: $\gamma\gamma$ as magenta stars, $\gamma Z$ as green circles, and $\gamma h$ as blue squares), and nonad (negative and positive bars in bottom panel) are shown within the scan (unshaded) range. The a priori $T_{72}$ channels are also shown (dot-dashed orange).
}
\label{fig:spectra}
\end{figure}

Figure~\ref{fig:spectra} shows the detrended spectra $\delta I$ of \G, rebinned at low (top panel) and medium (bottom panel) spectral resolutions $s$.
For comparison, the $\delta I_0=\delta I(\mbox{\Gbar})\bar{\Omega}/\Omega$ spectrum of the control \Gbar\ is also shown, scaled by the solid angle $\Omega$ ratio of the two disks.
Matched-filter blind scans of the native-bin spectra, summarized in Table \ref{tab:overview}, are shown for the $Z_l>1$ lines (cyan bars), triad (top panel: negative colored bars), and blind nonad (bottom panel: positive and negative bars).
The triad lines are seen to overlap the a priori $T_{72}$ triad energies (vertical dot-dashed orange lines).

\begin{table*}[tp]
\centering
\caption{Significance of \G\ spectral features, alone and combined with cluster studies.}
\label{tab:overview}
\setlength{\tabcolsep}{3pt}
\setlength{\extrarowheight}{0.4ex}%
\begin{tabular}{lcccccccccc}
\toprule
\shortstack{Feature\\ \,} & \shortstack{$\epsilon$ or $mc^2$\\ (GeV)} & \shortstack{$Z_l$\\ \,} & \shortstack{$Z_g$\\ \,} & \shortstack{$Z_{g,p}$\\ \,} & \shortstack{$Z_g$\\$(+\!\SJ)$} & \shortstack{$Z_g$\\$(+\SCT)$} & \shortstack{$Z_g$\\$(+\!\SJ\!+\!\SCT)$} & \shortstack{$Z_g$\\$(+\!\SJ\!+\!\SCTb)$} & \shortstack{$\{\epsilon_{\gamma\gamma},\epsilon_{\gamma Z},\epsilon_{\gamma h}\}$\\(GeV)} & \shortstack{$\{Z_{\gamma\gamma},Z_{\gamma Z},Z_{\gamma h}\}$\\ \,} \\
\midrule
\multirow{5}{*}{\shortstack[l]{Blind lines\\($f=0.1$)}} & $41.5_{-0.9}^{+1.0}$ & 1.6 & --- & --- & --- & --- & --- & --- & & \\
 & $74.2_{-1.6}^{+2.2}$ & 1.6 & --- & --- & --- & --- & --- & --- & & \\
 & $8.6_{-0.1}^{+0.3}$ & 1.5 & --- & --- & --- & --- & --- & --- & & \\
 & $17.7_{-2.0}^{+0.7}$ & 1.3 & --- & --- & --- & --- & --- & --- & & \\
 & $55.4_{-3.3}^{+3.2}$ & 1.0 & --- & --- & --- & --- & --- & --- & & \\
\midrule
\multirow{3}{*}{\shortstack[l]{Blind triads\\($f=0.01$)}} & $71.4_{-0.4}^{+0.9}$ & 1.9 & 0.9 & 1.0 & --- & --- & --- & --- & $\{71.4, 42.3, 16.6\}$ & $\{1.1, 1.2, 1.1\}$\\
 & $73.5_{-5.3}^{+0.8}$ & 0.9 & --- & --- & --- & --- & --- & --- & $\{73.5, 45.3, 20.2\}$ & $\{1.4, 0.0, 0.2\}$\\
 & $69.7_{-1.5}^{+4.6}$ & 0.9 & --- & --- & --- & --- & --- & --- & $\{69.7, 39.9, 13.5\}$ & $\{0.6, 0.8, 0.1\}$\\
\midrule
\multirow{2}{*}{\shortstack[l]{Blind nonad\\($f=0.05$)}} & $69.4_{-1.5}^{+2.1}$ & \multirow{2}{*}{1.5} & \multirow{2}{*}{0.7} & \multirow{2}{*}{0.8} & \multirow{2}{*}{---} & \multirow{2}{*}{---} & \multirow{2}{*}{---} & \multirow{2}{*}{---} & & \\
 & $73.7_{-3.1}^{+0.7}$ & & & & & & & & & \\
\midrule
$L_{43}$ & 43.2 & 0.8 & 0.9 & 1.2 & 1.7 & 4.1 & 4.2 & 2.9 & & \\
$C_{72}$ & 72.1 & 1.8 & 2.1 & 2.1 & 3.7 & 4.6 & 5.5 & 4.4 & $\{72.1, \text{---}, 17.7\}$ & $\{1.2, \text{---}, 1.3\}$\\
$T_{72}$ & 72.1 & 1.8 & 2.3 & 2.4 & 4.4 & 4.7 & 5.9 & 5.0 & $\{72.1, 43.2, 17.7\}$ & $\{1.2, 0.8, 1.2\}$\\
\SJ\ nonad & $\{69.7, 74.4\}$ & 1.0 & 1.4 & 1.5 & 4.6 & 4.3 & 6.1 & 5.2 & & \\
Model nonad & $\{69.7, 74.5\}$ & 0.9 & 1.4 & 1.4 & 3.9$^\dagger$ & 4.2 & 5.6$^\dagger$ & 4.6$^\dagger$ & & \\
$N_{72}$ & $\{70.6_{-0.4}^{+0.0}, 73.5_{-0.0}^{+0.4}\}$ & 1.7 & 1.9 & 2.0 & 4.6$^\ddagger$ & 4.5 & 6.1$^\ddagger$ & 5.2$^\ddagger$ & & \\
\bottomrule
\end{tabular}
\TblNote{Blind features: distinct $Z_l>1$ interior maxima of line, triad (top three shown including two with $Z_l\simeq0.9$), and nonad scans.
Other features have masses a priori fixed by cluster studies (only the mean mass in $N_{72}$), so can be Fisher-combined to give joint global $Z$ scores.
$Z_{g,p}$: $Z_g$ of \G\ with the Galactic-plane mask (\S\ref{subsec:regions}). \\
$^\dagger$With the trial-corrected blind \SJ\ nonad, as the model's masses were fitted to cluster data\cite{Keshet26Stack}.\\
$^\ddagger$At the \SJ\ masses\cite{Keshet26Stack}.
}
\end{table*}

\begin{figure}[tp]
\centering
\includegraphics[width=\columnwidth,trim={0.2cm 0cm 0.1cm 0cm},clip]{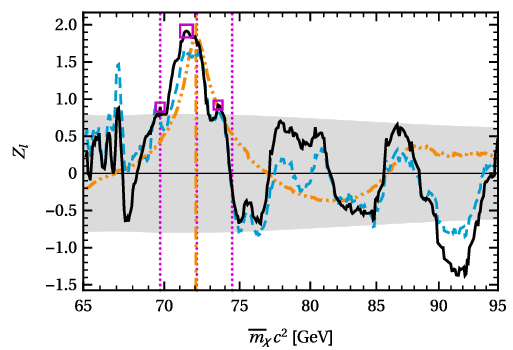}
\caption{Blind triad scan of \G\ (black solid line).
The strongest three triads
(open magenta squares, larger for $Z_l>1$) are close to the a priori $T_{72}$ (vertical dot-dashed orange) and two-species model (three vertical dotted magenta) masses.
Also shown are the $\pm1$ null standard deviation (gray band), a scan with all 4FGL-DR4 sources masked (within $0\smash{\dgrdot}15$; dashed cyan), and the anticipated scan
of a $72.1\GeV$ triad (double-dot-dashed orange).
}
\label{fig:triadscan}
\end{figure}

Figure~\ref{fig:triadscan} shows the blind triad scan.
The strongest $\overline{m}_\chi c^2=71.4_{-0.4}^{+0.9}\GeV$ ($Z_l\simeq1.9$; global $0.9\sigma$) triad accounts both for the strongest blind $41.5_{-0.9}^{+1.0}\GeV$ line overlapping the a priori $L_{43}$ ($\gamma Z$ channel of $T_{72}$), and for the $17.7_{-2.0}^{+0.7}\GeV$ blind line (its $\gamma h$ channel).

Interestingly, the second $73.5_{-5.3}^{+0.8}\GeV$ and third  $69.7_{-1.5}^{+4.6}\GeV$ triads, while weak ($Z_l\simeq0.9$, but above the detrended null standard deviation), overlap the third and top triads in the cluster stacking analysis.
Thus, the spectra of the GC and of the stacked clusters independently show the same three top blind triads.
These three triads account for three of the five $Z_l>1$ blind lines;
the other two are likely fluctuations (two such lines are most common, appearing in $35\%$ of the null realizations; more than two in $46\%$).

\begin{figure*}[tp]
    \centering
    \makebox[0.35\textwidth][l]{\hspace{0.066\textwidth}\makebox[0.268\textwidth]{\large\color{blue}Control}}%
    \makebox[0.32\textwidth][l]{\hspace{0.036\textwidth}\makebox[0.268\textwidth]{\large\color{blue}Analyzed}}%
    \makebox[0.32\textwidth][l]{\hspace{0.036\textwidth}\makebox[0.268\textwidth]{\large\color{blue}Null dispersion}}\\[2pt]
    \includegraphics[width=0.35\textwidth]{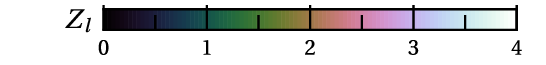}%
    \includegraphics[width=0.32\textwidth]{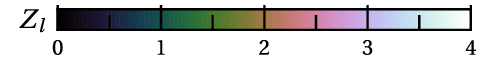}%
    \includegraphics[width=0.32\textwidth]{Figures/GC_NonadMaps_ColorBar.eps}\\
    \MapPanelRow{0.35}{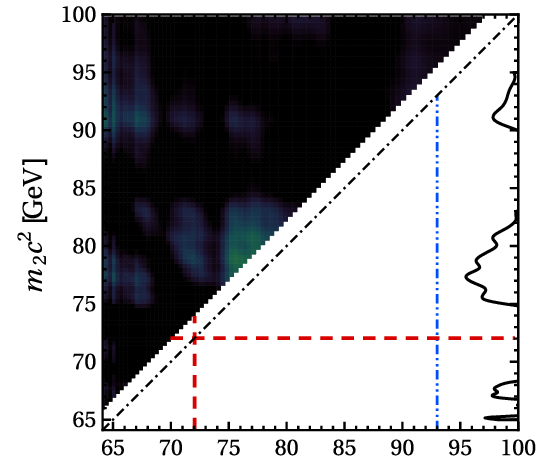}{-0.8}{-2.5}{stack\\(observer frame)}{\texttt{S}}%
    \MapPanel{0.32}{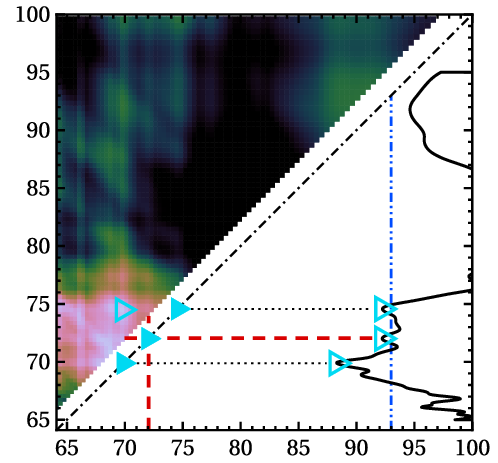}{0.2}{0.3}{stack\\(cluster frame)}%
    \MapPanel{0.32}{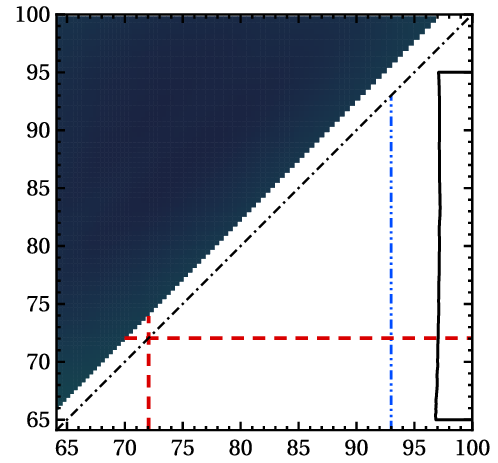}{0}{0}{$\sigma($\texttt{S}$)$}\\
    \MapPanelRow{0.35}{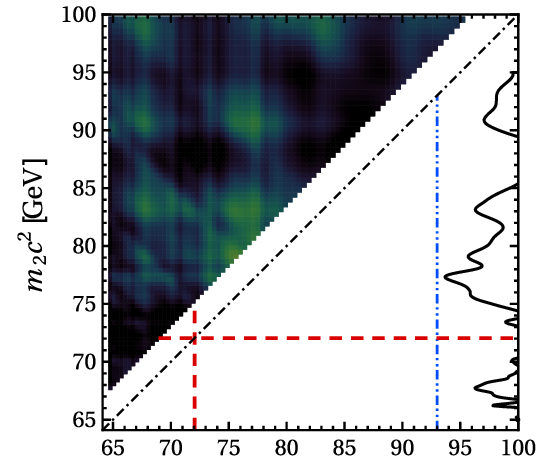}{0}{-2.5}{observer frame\\+ ambient}{\texttt{J}}%
    \MapPanel{0.32}{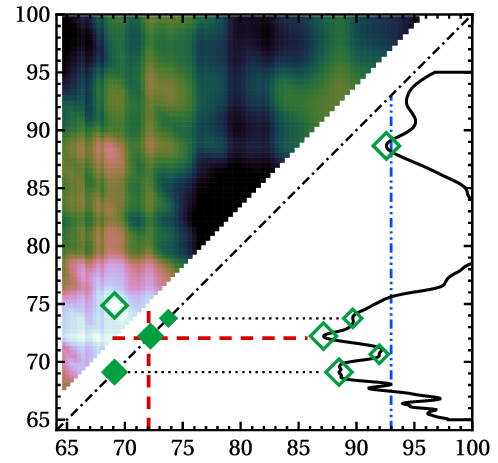}{0}{0}{stack +\\correlation}%
    \MapPanel{0.32}{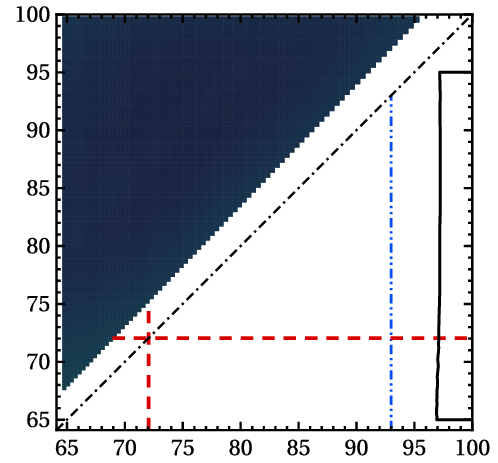}{0}{0}{$\sigma($\texttt{J}$)$}\\
    \MapPanelRow{0.35}{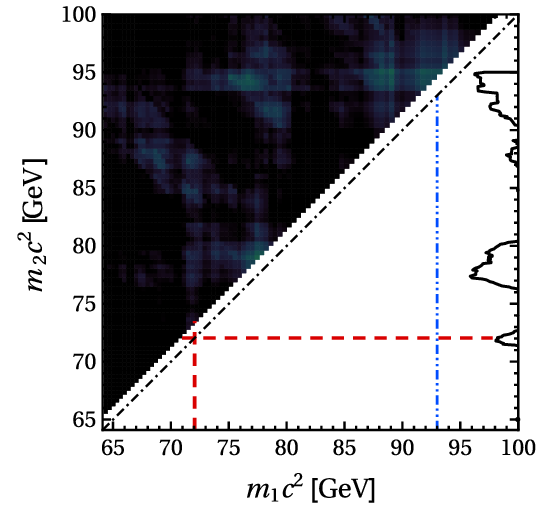}{0}{-2.2}{anticenter disk\\($15\smash{\dgrdot}7$ radius)}{\texttt{G}}%
    \MapPanel{0.32}{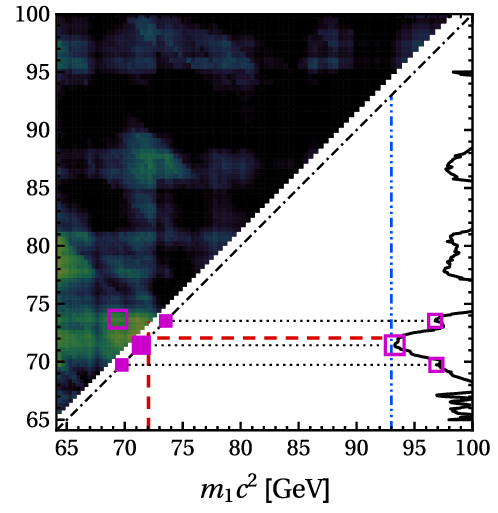}{0}{0}{GC\\(\texttt{G})}%
    \MapPanel{0.32}{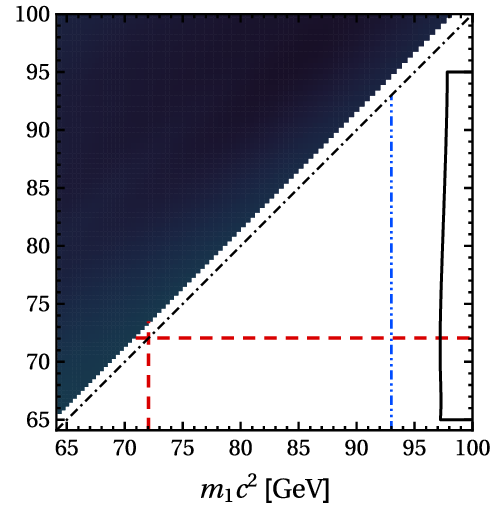}{0}{0}{$\sigma($\texttt{G}$)$}\\
    \includegraphics[width=0.35\textwidth]{Figures/GC_NonadMaps_ColorBarLeftColumn.eps}%
    \includegraphics[width=0.32\textwidth]{Figures/GC_NonadMaps_ColorBar.eps}%
    \includegraphics[width=0.32\textwidth]{Figures/GC_NonadMaps_ColorBar.eps}
    \caption{
        Nonad and triad $\max(Z_l,0)$ scans of \G\ (bottom row; magenta squares) in comparison with cluster stacking (\texttt{S}; top row; cyan right triangles) and \SAll\ joint with eROSITA cross-correlation (\texttt{J}; middle row; green diamonds) rest-frame analyses.
        Each row shows the analyzed spectrum (middle column) alongside its null standard deviation (right column) and a control spectrum showing that the pipeline generates no signal (left column).
        Nonad maps ($m_1<m_2$; color scale common to all panels) mark the strongest blind nonad (open symbol).
        Triads (scan as black curve on the right $m_2$ axis) above the $Z_l=2$ threshold (double-dot-dashed blue) are shown for the nominal $f=0.015$ as large symbols and for close-scan $f=0.01$ as small symbols (empty on the black curve; the three strongest joined by dotted lines with filled counterparts on the dot-dashed $m_1=m_2$ diagonal); the three strongest triads of \G\ are shown despite not reaching the threshold.
        Also shown is the 72.1 GeV mass of the a priori $T_{72}$ triad (dashed red lines).
    }
    \label{fig:scans}
\end{figure*}

Figure~\ref{fig:scans} shows the blind nonad (in color) and triad (black curve on the $m_2$ right axis) scans of \G\ in its bottom row.
Also shown, for comparison on a common color scale, are analogous scans of cluster stacking (\SAll; top row) and joint stacking and eROSITA cross-correlation (\SJ; middle row) rest-frame analyses.
Each row shows scans of the analyzed spectrum in the middle column, alongside its null standard deviation (right column) and a control spectrum that tests pipeline systematics (left column: \Gbar\ for \G, observer-frame stacking for \SAll, combined with the non-correlated spectrum for \SJ).

The $\{69.4_{-1.5}^{+2.1}, 73.7_{-3.1}^{+0.7}\}$ GeV strongest and only $Z_l>1$ blind nonad of \G\ agrees with the blind nonads of \SAll\ and of \SJ\ (empty symbols on nonad maps), and is consistent with the two-species model.
This $Z_l\simeq1.5$ nonad ($0.7\sigma$) is dominated by its intermediate triad, which coincides with the strongest blind triad and with $T_{72}$.
The anticenter disk \Gbar\ (bottom left panel) shows no features; its strongest nonad and triad have $Z_g\simeq-0.8$.

\subsection{Fixed-mass tests}
\label{subsec:fixedresults}

Fixing the triad mass at the 72.1 GeV implied by the a priori $L_{43}$ or $T_{72}$
replaces the triad scan by a direct test of $T_{72}$, free of multiple-trial corrections.
The observed $T_{72}\simeq1.84$ corresponds to $p\simeq0.011$ in Monte Carlo ($2.3\sigma$).
The three channels contribute comparably, $\{Z_{\gamma\gamma}, Z_{\gamma Z}, Z_{\gamma h}\}\simeq\{1.2, 0.8, 1.2\}$, consistent with the channel ratios of the clusters (see Appendix~\ref{app:weights}).
Without the 43.2 GeV line,
its companions $C_{72}$ give $Z_l\simeq1.8$ ($p\simeq0.017$, $2.1\sigma$), whereas $L_{43}$ alone gives
$Z_l\simeq0.8$ ($0.9\sigma$).

Previous cluster studies indicate a few similar but slightly different nonads, which we test at their fixed masses\cite{Keshet26Stack}: the \SAll\ nonad gives $Z_l\simeq0.9$ ($1.2\sigma$), the \SJ\ nonad gives $Z_l\simeq1.0$ ($1.4\sigma$), and the model nonad gives $Z_l\simeq0.9$ ($1.4\sigma$).
Fixed only by its intermediate $T_{72}$ triad, the nonad $N_{72}$ peaks at $\{70.6_{-0.4}^{+0.0}, 73.5_{-0.0}^{+0.4}\}$ GeV with $Z_l\simeq1.7$ ($1.9\sigma$, trial-corrected for its free mass).

With the Galactic-plane mask applied to \G, the global significance ($Z_{g,p}$ in Table~\ref{tab:overview}) exceeds $Z_g$ in all cases (except a practically unchanged $C_{72}$), so the nominal plane-unmasked \G\ is conservative.

The GC disk \G\ is independent of the cluster studies because there is no sky overlap even with the nearby Ophiuchus (its signal regions), while \SJ\ and \SCT\ are independent of each other\cite{Keshet26Stack}, so the respective $p$-values can be Fisher-combined; see Table~\ref{tab:overview}.
Thus, $T_{72}$, the \SJ\ nonad, and $N_{72}$ can be combined with \SJ, reaching $4.4\sigma$, $4.6\sigma$ and (at the \SJ\ masses) $4.6\sigma$.
Combined also with \SCT, they become $5.9\sigma$, $6.1\sigma$, and $6.1\sigma$,
whereas using \SCTb\ instead of \SCT\ gives $5.0\sigma$, $5.2\sigma$, and $5.2\sigma$.

\section{Signal properties and tests}
\label{sec:tests}

Focusing mainly on $T_{72}$ in \G, we estimate its cross section (\S\ref{subsec:sigma}) and radial profile (\S\ref{subsec:profile}),
examine different sky regions and WIMP masses (\S\ref{subsec:controls}),
test for artifacts, the signal's distribution within \G, and sensitivity to alternative cuts and pipeline choices
(\S\ref{subsec:robustness}), and compare the signal to previous line searches (\S\ref{subsec:previous}).

\subsection{Cross sections and boost ratios}
\label{subsec:sigma}

As in the cluster studies, we parameterize the cross section using the $\gamma\gamma$ channel for $p$-wave annihilation.
For a given halo model, $\Sigma_0$ is the $\gamma\gamma$ cross section measured from $Z_{\gamma\gamma}$ alone, divided by its loss factor $\mathcal{F}_{\gamma\gamma}$ (see Appendix~\ref{app:injection}).
For the nominal NFW halo, we find $\Sigma_0/(10^{-22}\cm^3\se^{-1})$ of $6.5\pm7.0$ in \G,
$2.3\pm8.3$ in the $3\smash{\dgrdot}2$ GC disk, $5.5\pm6.0$ in the $12\smash{\dgrdot}8$ disk,
and $5.2\pm6.4$ or $5.1\pm4.8$ in the disjoint annuli (\S\ref{subsec:profile}) averaged within $6\smash{\dgrdot}4$ or $25\smash{\dgrdot}6$.
More generally (see Appendix~\ref{app:halos}), for different cuspy halos $\Sigma_0$ spans $(1.5$--$23)\times10^{-22}\cm^3\se^{-1}$, whereas cored halos span $(5.5$--$20)\times10^{-21}\cm^3\se^{-1}$.

For $p$-wave annihilation in NFW halos, the GC-to-cluster boost ratios $D_{\textrm{S}}/D$ and $D_{\textrm{X}}/D$ are the $\Sigma_0$ of \G\ divided by the loss-corrected $\overline{\sigma v}_{p,\gamma\gamma}/D_{\textrm{S}}$ for the stacking analyses and $\overline{\sigma v}_{p,\gamma\gamma}/D_{\textrm{X}}$ for the eROSITA cross-correlation analysis. For the former, we obtain
$10^3D_{\textrm{S}}/D\simeq2.4_{-2.4}^{+3.2}$ for \SAll, or $3.5_{-3.5}^{+5.2}$ for its tertile mean,
which weights the clusters by their predicted signal\cite{Keshet26Stack}. For the latter,
we find $10^3D_{\textrm{X}}/D\simeq0.6_{-0.6}^{+2.9}$ for the modeled redshift distribution of clusters, and $1.4_{-1.4}^{+6.6}$, $2.0_{-2.0}^{+9.7}$, or $2.9_{-2.9}^{+14.1}$ if
the signal is confined to $z<0.1$, to $z<0.05$, or taken in the observer frame and corrected only for detrending losses.
For $d$-wave ($\beta^4$ instead of $\beta^2$) or $f$-wave ($\beta^6$) annihilation,
the nominal results become $D_{\textrm{S}}/D\simeq0.05_{-0.05}^{+0.07}$ or $1.4_{-1.4}^{+1.9}$ ($0.09_{-0.09}^{+0.16}$ or $3.0_{-3.0}^{+5.7}$ for the tertile mean) and $D_{\textrm{X}}/D\simeq0.02_{-0.02}^{+0.11}$ or $1.0_{-1.0}^{+4.6}$, with \SCW\ kept at its nominal $\beta^2=10^{-5}$.

The above ratios assume a constant DM velocity dispersion in the Galaxy.
Adopting instead the isotropic Jeans dispersion of the halo alone, which declines toward the GC, raises the $p$-wave $\Sigma_0$ and both ratios by a factor of $3.5$ ($9.5$ for $\beta^4$ and $22$ for $\beta^6$ scaling), whereas the Jeans dispersion incorporating the bulge and disk lowers them by a factor of $1.4$ ($1.9$ and $2.8$); see Appendix~\ref{app:halos}.

Figure~\ref{fig:forest} shows the $p$-wave cross section $\Sigma_0$ estimated above in \G, in the $3\smash{\dgrdot}2$ disk, and in the disjoint annuli averaged over angular distances $\psi<6\smash{\dgrdot}4$ or $\psi<25\smash{\dgrdot}6$.
Nominal cluster estimates are shown in the bottom three rows (filled labeled symbols).
Results are shown also for $d$-wave (second abscissa) and $f$-wave (third) annihilation, so gaps between GC estimates (fixed in the figure) and clusters (empty symbols for $d$-wave and smaller for $f$-wave) indicate the $D_{\textrm{S}}/D$ and $D_{\textrm{X}}/D$ ratios.

\begin{figure}[tp]
\centering
\includegraphics[width=\columnwidth,trim={0.2cm 0.2cm 0cm 0cm},clip]{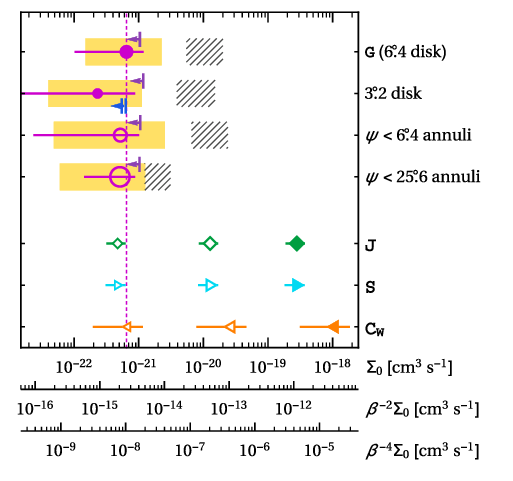}
\caption{Loss-corrected $\gamma\gamma$ cross section $\Sigma_0$ (labeled symbols with $\pm1$ standard deviation bars).
GC estimates (top rows) include primary disks (filled circles) and annuli (empty), the nominal \G\ disk (dotted vertical line), cuspy (shaded yellow) vs. cored (hatched) ranges, $14$-year 95\% upper limits\cite{FosterEtAl23} (purple arrows), and a preliminary 15.4-year limit\cite{GilibertiEtAl25} (within $3^\circ$, blue double-bar arrow).
Results shown for $p$-wave (nominal; cluster symbols filled), $d$-wave (second axis, smaller empty symbols) and $f$-wave (third axis, smallest) annihilation.
}
\label{fig:forest}
\end{figure}

The high-latitude, non-correlated ambient spectrum, which shows no triad\cite{Keshet26Corr}, provides a stronger upper limit on the cross section for shallower Galactic radial profiles.
For the nominal halo we obtain, for equal channel brightness,
$\Sigma_0<4.0\times10^{-21}\cm^3\se^{-1}$ (expected $95\%$ sensitivity), which exceeds the nominal measurement by a factor $\sim6$.
For the cored Burkert halo, the ambient bound barely changes, whereas $\Sigma_0$ rises to $(1.2\pm1.3)\times10^{-20}\cm^3\se^{-1}$, so this halo is (mildly, due to the uncertainty) disfavored.

\subsection{Radial profiles: consistent with NFW DM halo}
\label{subsec:profile}

\begin{figure}[tp]
\centering
\ProfilePanel{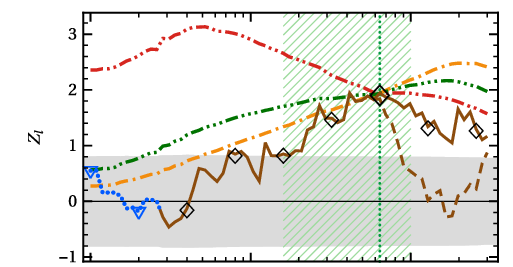}{Disks}\\
\vspace{-0.11cm}
\ProfilePanel{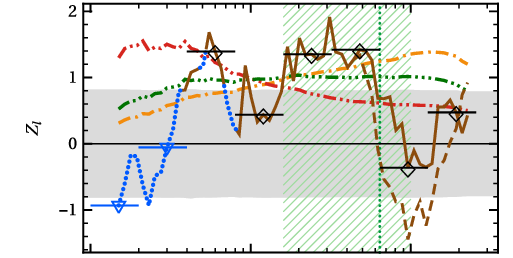}{\shortstack{\,\\Annuli}}\\
\vspace{-0.11cm}
\ProfilePanel{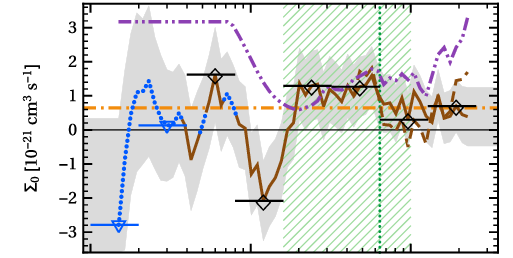}{\shortstack{\, \\ \, \\ \, \\ Annuli}} \\
\vspace{-0.11cm}
\ProfilePanel{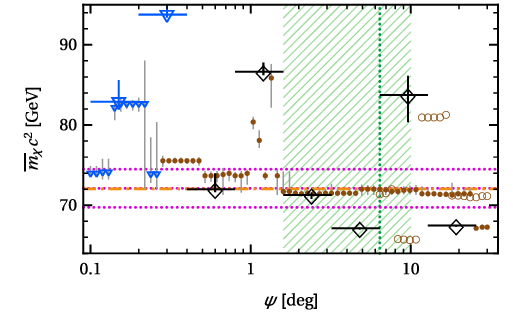}{\shortstack{Annuli\\ \, \\ \, \\ \, \\ {\scriptsize $+$disks}}}
\vspace{-0.7cm}
\caption{
    Radial profiles of (top to bottom) disk $T_{72}$ and annulus $T_{72}$, $\Sigma_0$, and blind $\overline{m}_\chi$, with indicated nominal (vertical dotted green) and viable (hatched) radii.
    Results shown with (brown, solid curves and disks) and without (dashed and circles) the Galactic-plane mask, alongside null and error bands (gray):
    primary disks and disjoint annuli (black diamonds), stiff regions (blue dotted curves and down-triangles),
    and nominally expected (dot-dashed orange) plane-masked halo, $\Sigma_0$ of \G, and $T_{72}$ mass.
    Also shown: plane-masked $\propto\psi^{-1.6}$ (double-dot-dashed red) and best-fit gNFW (triple-dot-dashed green) models, previous limits (double-dot-dashed purple), and model triads (horizontal dotted magenta).
}
\label{fig:profile}
\end{figure}

Figure~\ref{fig:profile} shows $T_{72}$ in disks and annuli spanning $0\smash{\dgrdot}1<\psi<30\dgr$ angular distances from the GC,
both with (brown solid curves and disks) and without (dashed and circles) the Galactic-plane mask.
The triad excess is locally noticeable starting $\sim0\smash{\dgrdot}4$, persists to $\sim6\dgr$, and then drops sharply; consequently,
the disk excess rises with its radius $R$ from $\lesssim1\dgr$ to $\sim4\dgr$ and remains level to $\sim10\dgr$ before declining slowly.
The signal is stronger with the mask, which reduces Galactic-plane contamination and keeps the signal visible at larger radii.
Of the disks and annuli in Fig.~\ref{fig:profile}, only those within $\sim1^\circ$ are stiff (marked blue, dotted curves or down-triangles), with or without the mask.

Expected $Z_l$ profiles for the nominal NFW halo (dot-dashed orange), the angular $\propto\psi^{-1.6}$ profile inferred from the steep end of the GeV excess \cite{DiMauro21} (double-dot-dashed red), and a cored Burkert halo (not plotted) are modeled.
Each is PSF-smoothed, plane-masked, and normalized to the plane-masked \G, the latter thus assumed the real signal.
The resulting $\chi^2\simeq6.3$, $12.6$, and $135$ for nine degrees of freedom (eight annuli and the central $0\smash{\dgrdot}1$ disk) favor NFW over the power law (by $3.1\sigma$) and the cored halo ($>5\sigma$).
If the true brightness of \G\ were one standard deviation below that measured, NFW would still be favored over the $\psi^{-1.6}$ profile (by $1.6\sigma$) and the cored halo ($>5\sigma$).

A gNFW DM density profile $\propto (1+r/r_s)^{\alpha-3}r^{-\alpha}$, with the $r_s=20\kpc$ scale radius of the nominal halo (Appendix~\ref{app:halos}), tests the inner slope $\alpha$ of the halo;
the above $\psi^{-1.6}$ profile corresponds to $\alpha\simeq1.3$.
Normalized to the plane-masked \G\ and fitted to the nine plane-masked disjoint regions (triple-dot-dashed green),
$\alpha\simeq1.10_{-0.13}^{+0.05}$, with $\chi^2\simeq5.7$ for eight degrees of freedom, insignificantly better than NFW.

The bottom three panels in Fig.~\ref{fig:profile} are based on annuli about the GC (each spanning a factor 2 in radius, with a large symbol midway); the bottom panel also shows (small symbols) nested disks.
Within the nominal $6\smash{\dgrdot}4$ disk, different annuli contribute to the signal.
Its seven disjoint annuli (including the central $0\smash{\dgrdot}1$ disk) give $\Sigma_0$ consistent with that of \G\ ($\chi^2\simeq5.2$ for six degrees of freedom about their weighted mean).
The two annuli outside \G\ jointly give $\Sigma_0=(5.0\pm7.1)\times10^{-22}\cm^3\se^{-1}$, only $0.1$ standard deviations below \G.

The small symbols in the bottom panel show the mass of the strongest blind triad in each nested disk,
with its $\Delta Z_l^2=1$ interval.
In all $1\smash{\dgrdot}6$--$23\smash{\dgrdot}5$ plane-masked and all $1\smash{\dgrdot}6$--$7\smash{\dgrdot}6$ plane-unmasked disks, the strongest blind triad (bottom panel) lies in the range $71.3$--$72.1\GeV$ ($72.0\GeV$ in the plane-masked \G) consistent with the $T_{72}$ mass well within the LAT IRF.
Note, however, that nested disks share photons.

The analogous profiles of the $N_{72}$ nonad (see Appendix~\ref{app:profileN}) resemble those of $T_{72}$, mainly diluted by the weaker and noisier outer triads, although $N_{72}$ exceeds its $T_{72}$-only expectations within \G: slightly in \G\ itself ($1.7$ vs.~$1.6$, plane-masked), more in its two outer annuli.
While $N_{72}$ masses scatter among disjoint annuli,
every plane-masked nested disk from $1\smash{\dgrdot}1$ to $12\smash{\dgrdot}8$ indicates the same $\{70.6, 73.5\}\GeV$ masses as \G\ (but shares some of its photons).

\begin{figure*}[tp]
\centering
\includegraphics{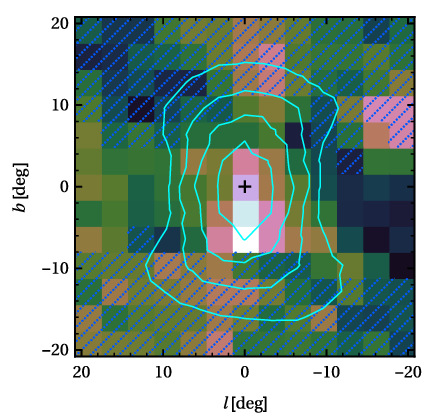}\hfill\includegraphics{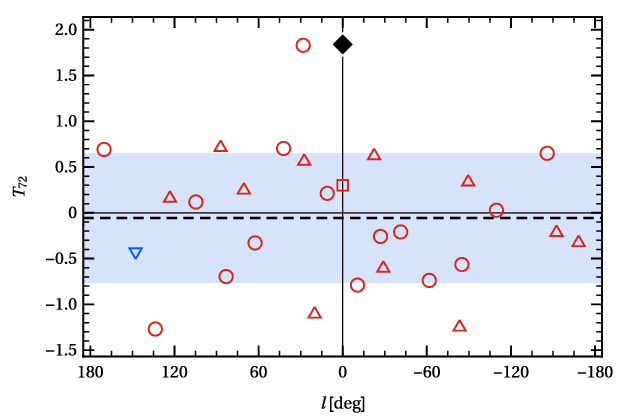}\\[2pt]
\includegraphics[width=\textwidth]{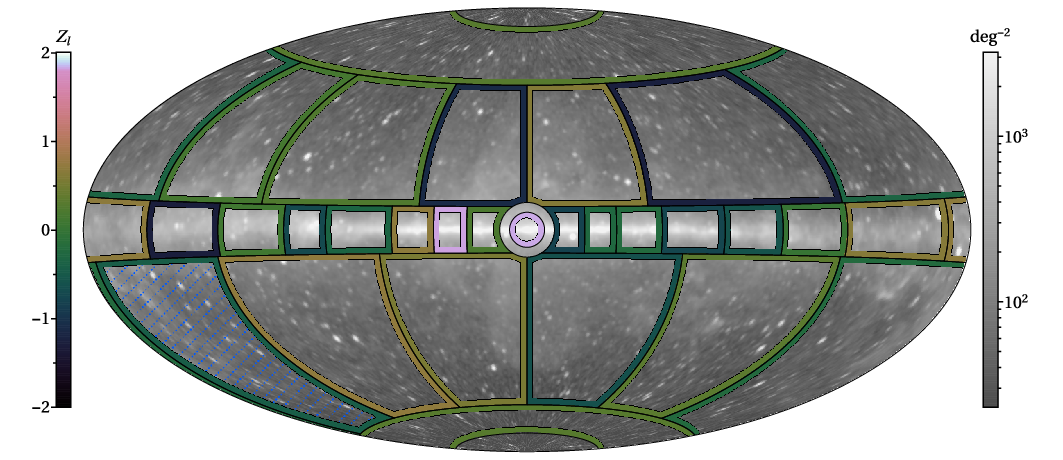}
\caption{Plane-unmasked $T_{72}$ in \G\ vs.~away from the GC: joint colorbar for scanning the $R=6\smash{\dgrdot}4$ disk in $\{l,b\}$ steps of $R/2$ (upper left) and for the $28$ equal-photon control regions (all weaker in $T_{72}$ than \G) indicated across the sky (bottom; colored edges on a Hammer $3$--$100\GeV$ photon-count map with $0\smash{\dgrdot}5$ Gaussian smoothing and right gray bar) and plotted vs.~$l$ (upper right: \G\ black diamond, red circles and up-triangles for controls in and out of plane, square for polar control; shaded mean $\pm1$ control standard deviation).
Stiff regions are indicated (blue, hatched and down-triangles).
NFW model expectations are overplotted (top-left, normalized to the GC disk; cyan contours from 0.9 of its $T_{72}$, spaced by factors of $\smash{\sqrt2}$).
}
\label{fig:ctrl64}
\end{figure*}

\subsection{Signal vanishes off-GC or off-mass}
\label{subsec:controls}

Figure \ref{fig:ctrl64} shows that $T_{72}$ fades if \G\ is moved away from the GC, both when translated locally (top left panel) and when replaced by an equal-photon control outside the GC (top right and bottom panels).
Here, to test the effect of the Galactic plane and to maximize the number of controls, the plane is unmasked.

None of the 28 controls of \G\ tiling the sky reaches its $T_{72}$ (giving $Z_g>1.8$), which lies $2.7$ control standard deviations above the corresponding mean (one-sided Student's $t$-test: $2.5\sigma$).
No control reaches the $C_{72}$ of \G\ either (same $Z_g$), whereas one exceeds its $N_{72}$ and three its \SJ\ nonad ($Z_g\simeq1.8$ and 1.2).
The blind, less significant triad and nonad maxima are exceeded by 7 and 11 of the 28 controls ($Z_g\simeq0.7$ and $0.3$).

With all 4FGL-DR4 sources masked to $0\smash{\dgrdot}15$, 30 controls can be formed across the sky with photon number equal to the 4FGL-masked \G. None of these controls reaches its $T_{72}\simeq1.6$ ($Z_g>1.8$).
With the 4FGL sources masked but the cusp retained, one control (discussed below) of $29$ exceeds the $T_{72}\simeq1.5$ of the GC disk ($Z_g\simeq1.8$).

Appendix \ref{app:ctrl} shows analogous results for the $3\smash{\dgrdot}2$ disk.
Here, one control (discussed below) of $64$ exceeds the $T_{72}\simeq1.5$ of the GC disk ($Z_g\simeq2.2$).
With all 4FGL-DR4 sources masked, three of the $71$ controls exceed its $T_{72}\simeq1.2$ ($Z_g\simeq1.7$).
With 4FGL sources masked but the cusp retained, four of $67$ controls exceed the $T_{72}\simeq1.0$ of the GC disk ($Z_g\simeq1.6$).

The one control stronger than the $3\smash{\dgrdot}2$ GC disk overlaps with the
one control stronger than the cusp-retaining 4FGL-masked $6\smash{\dgrdot}4$ GC disk
and the one control nearly as strong as \G.
The excess arises from a $1\smash{\dgrdot}6$ disk at $\{l,b\}\simeq\{27\smash{\dgrdot}6,0\smash{\dgrdot}8\}$ where $T_{72}\simeq2.1$, vanishing inside $0\smash{\dgrdot}4$.
Its \SJ\ nonad exceeds that of \G, and masking 4FGL sources strengthens the excess (to $T_{72}\simeq2.4$).
However, this excess is consistent with a fluctuation: among 64 controls, at least one exceeding the $T_{72}$ measured in the $3\smash{\dgrdot}2$ GC disk is expected by chance with $70\%$--$90\%$ probability.

The image in the top-left panel is obtained by offsetting the nominal radius $R=6\smash{\dgrdot}4$ disk in $\{l,b\}$ steps of $R/2$; the excess is seen to approximately follow the NFW distribution (cyan contours).
To quantify the agreement with different halos, we repeat the process with the Galactic plane and Ophiuchus masked, normalizing the distribution to the plane-masked \G, thus assuming the latter is the real signal.
With their overlaps accounted for by shared photons, the 168 offset disks then give $\chi^2\simeq100$ for the NFW halo ($107\pm12$ expected from noise), again favoring it over the $\psi^{-1.6}$ profile (by $2.4\sigma$) and the cored halo ($>5\sigma$).

If the true brightness of \G\ were one standard deviation below that measured, NFW would still be favored over the $\psi^{-1.6}$ profile (by $1.7\sigma$) and the cored halo ($>5\sigma$).
A gNFW fit to the offset disks indicates $\alpha\simeq1.10_{-0.13}^{+0.07}$, with $\chi^2\simeq99.6$ ($107\pm12$ expected from noise), similar to the annular fit in \S\ref{subsec:profile} and again consistent with NFW.

Appendix~\ref{app:offsig} shows that away from the $T_{72}$ annihilation lines, \G\ is ordinary among its controls.
At each of the $205$ triad masses of the blind scan with no line within $\pm5\%$ of a $T_{72}$ channel, \G\ lies at most $1.3$ control standard deviations above their mean, against 2.7 for $T_{72}$.
The mean $Z_l$ of these triads, or of the 1322 such lines of the blind line scan, each fitted with $T_{72}$ channel-masked as well and with no filter weight in these masked channels, defines the off-signal $T_{\rm off}$ triad and $L_{\rm off}$ line statistics.
With 10 and 20 of the 28 controls exceeding those of \G, it is found ordinary ($Z_g\simeq0.4$ and $-0.6$).

\subsection{Consistency tests}
\label{subsec:robustness}

To test for instrumental or wide-sky artifacts, all photons farther than $10^\circ$ from the GC, without masking the plane, are summed into one spectrum holding $\sim29$ times the photons of \G. An artifact holding the same fraction of the photons as the excess in \G\ would give there $T_{72}\simeq8.0\pm4.5$, against the observed $T_{72}\simeq-0.25$.
Hence, wide-sky artifacts can contribute no more than $18\%$ of the GC excess ($95\%$ confidence), and an artificial triad is disfavored by 1.8 standard deviations (the most possible given the uncertainty of \G\ itself).

Similarly, masking 4FGL sources or summing photons only beyond $20^\circ$ from the GC disfavors a wide-sky $T_{72}$ by $1.8$--$1.9$ standard deviations, a wide-sky $N_{72}$ at the masses of \G\ by $1.7$, and a wide-sky \SJ\ nonad, weaker in \G, by $1.2$.
Other features are similarly not seen in the wide-sky spectrum. The strongest blind line, triad, and nonad reach $Z_g\simeq-0.5$, $-2.0$ and $-2.3$ (when accounting for the scatter, $1.5$ times their null standard deviation, compared to $1.0$ in \G) in the wide-sky spectrum, thus found feature-free.
The wide-sky spectrum also shows no lines near our $\gamma h$ channels, although it contains the high-latitude region of a continuum excess reported \cite{Totani25} to peak near $20\GeV$ and argued \cite{FosterEtAl26} to trace the Fermi bubbles rather than DM.

A true signal should contribute to \G\ symmetrically in position angle about the GC, within noise.
The north and south halves of \G\ give $T_{72}\simeq0.5$ and $2.3$, and the east and west halves give $T_{72}\simeq1.2$ and $1.6$.
These results are consistent with position-angle symmetry: the largest deviation from the expected $T_{72}$,
$1.7$ null standard deviations in the southern half, should arise by chance with $\sim20\%$ probability among four such tests ($\sim60\%$ including the seven concentric section tests).

Five of the seven concentric sections of \G\ (inner disk and disjoint annuli) are positive.
Excluding the central $0\smash{\dgrdot}8$ or $1\smash{\dgrdot}6$ of \G\ leaves $T_{72}\simeq1.7$ ($2.1\sigma$), above the 1.6 and 1.5 expected for the nominal halo, so the central degrees do not carry too much of the excess.
Masking all 4FGL-DR4 sources within $\{0\smash{\dgrdot}15, 0\smash{\dgrdot}3, 0\smash{\dgrdot}5\}$ removes $\{10\%,35\%, 68\%\}$ of the disk, leaving $T_{72}\simeq\{1.6, 1.1, 1.1\}$, consistent with the expected $\{1.8, 1.5, 0.9\}$.
Thus 4FGL-masked but with the cusp within $0\smash{\dgrdot}3$ of the GC retained, $T_{72}\simeq\{1.5, 1.0, 0.8\}$ vs.~the expected $\{1.8, 1.6, 1.1\}$.
All these results are consistent with the nominal halo within 1.2 standard deviations.

Our pipeline variation tests change $T_{72}$ by at most $0.4$ and $\Sigma_0$ by at most $40\%$.
GPR correlation lengths of $0.18$--$0.63$ decades give $T_{72}\simeq1.8$--$2.2$, alternative linear fits over $5$--$100$ or $3$--$150\GeV$ give $1.8$, and matched filters widened $1.5$ or $2$ times, with or without their channel masks widened alike, give $T_{72}\simeq1.7$ or $1.5$.
Calibrated, these variants give $Z_g\simeq2.2$--$2.7$ for $T_{72}$ (2.4 for the nominal pipeline on the same realizations), and $1.7$--$2.4$ for $N_{72}$ where it peaks at the masses of \G; wider filters lower $Z_l$ but raise $Z_g$.
We conclude that the signal is robust.

\subsection{Previous line searches are consistent with excess}
\label{subsec:previous}

Previous LAT data searches for GC lines show a local excess near all three $T_{72}$ channels.
In a 14-year analysis\cite{FosterEtAl23}, an excess at $\sim71\GeV$ appears in all variants with $Z_l=\sqrt{\mathrm{TS}}\simeq1.3$--$3.0$ (Figs.~4, 5, 18 and 19 therein, where TS is the test statistic); the nominal, plane-masked fit therein indicates $Z_l\simeq1.8$.
Without a plane mask, as in our \G, this excess is the strongest feature, whether interpreted as annihilation or decay ($Z_l\simeq2.3$ and 3.0; Fig.~18 therein).
The 14-year analysis attributed the feature to Galactic-plane emission, as it weakened with its plane mask (to $Z_l\simeq1.8$ and $Z_l\simeq1.4$), but $T_{72}$ strengthens with our plane mask (\S\ref{subsec:profile}) and exceeds all 28 controls of \G\ tiling the sky including 15 in the plane (\S\ref{subsec:controls}).

In addition, the nominal fit of the 14-year search shows excess emission at $\sim41\GeV$ ($Z_l\simeq2.1$) and $\sim16\GeV$ ($Z_l\simeq1.8$, rising to 2.9 for its narrower energy window; Fig.~19 therein).
Thus, three of the five $Z_l>1.5$ excess lines of the search below $100\GeV$ overlap the lines $\{71.4, 42.3, 16.6\}\GeV$ of our strongest blind triad (compare Fig.~4 therein with our Table~\ref{tab:overview}).
At the exact a priori energies of $T_{72}$, the line fits of that search within $3^\circ$ of the GC are all positive, as ours are, and combined give  $T_{72}\simeq1.2$.

A preliminary 15.4-year search\cite{GilibertiEtAl25} similarly shows a local excess near our $\gamma Z$ line, its $\sqrt{\mathrm{TS}}$ within $3^\circ$ rising from 1.3 at $43\GeV$ to 1.9 near $47\GeV$ (Fig.~2 therein).
At $43\GeV$, our flux exceeds the flux fitted by that search by 1.4 standard deviations (for independent noise), so the two studies are statistically consistent even before accounting for methodological differences.
The stated sensitivity of that search is insufficient for detecting the other channels, placing our $\gamma\gamma$ and $\gamma h$ lines at about 0.4 and 0.8 of its $95\%$ limits.

Tabulated GC line searches\cite{AckermannEtAl15Lines,FosterEtAl23} are hardly sensitive to the $\gamma\gamma$ and $\gamma h$ lines of $T_{72}$ at the levels we find.
The $\{\gamma\gamma, \gamma Z, \gamma h\}$ line fluxes of our $3\smash{\dgrdot}2$ disk lie at $\{0.12, 0.46, 0.25\}$ of the 95\% upper limits found within $3^\circ$ of the GC in the LAT $5.8$-year line search\cite{AckermannEtAl15Lines}.
Within $3^\circ$, our line fluxes would appear in the 14-year search at $Z_l\simeq\{0.4, 3.0, 0.7\}$,
exceeding its fitted fluxes by $\{0.1, 0.9, 0.1\}$ standard deviations of the difference (for independent noise).

Indeed, the limits of the 14-year search lie above our $\Sigma_0$ in \G, in the $3\smash{\dgrdot}2$ disk, and in both $\psi<6\smash{\dgrdot}4$ and $\psi<25\smash{\dgrdot}6$ disjoint annuli sets (see Fig.~\ref{fig:forest}).
The limits also lie above, or less than one of our standard deviations below, each of our individual annuli (Fig.~\ref{fig:profile}, double-dot-dashed purple curve in the third panel; Appendix~\ref{app:limits}).

Overall, statistical effects readily account for all modest differences with respect to previous Pass 8 searches, even before accounting for different event selections and continuum models.

\section{Two-species model refined}
\label{sec:model}

In the two-species model\cite{Keshet26Stack}, $T_{72}$ is the cross-annihilation triad of two species (denoted $\chi_1$ and $\chi_2$) with their own $\sim70$ and $\sim74\GeV$ self-annihilation triads.
We refit the model's masses with the plane-masked GC included and fit its nine $p$-wave cross sections (in \S\ref{subsec:modelfit}), assuming the latter common to the GC and clusters up to one normalization factor, and then examine the resulting channel ratios and relative triad strengths (in \S\ref{subsec:modelratios}).

\subsection{Masses and cross sections fitted with the GC}
\label{subsec:modelfit}

The WIMP masses in the model were fitted\cite{Keshet26Stack} to \SAll, \SMW\ (\SCW\ with the \SAll\ clusters masked), and \SCT.
The GC is independent of the clusters (\S\ref{subsec:fixedresults}), so its map of the nonad $Z_l$ over mass pairs can join the fit.
The fitted masses then become $69.7^{+0.5}_{-0.6}$ and $74.2^{+0.7}_{-0.5}\GeV$, with the intermediate triad at $72.0^{+0.3}_{-0.2}\GeV$, all within the intervals of the cluster fit.
Forcing the four data sets to these common masses lowers their summed $Z_l^2$ by only 3.6 with respect to their separate maxima.
If the true masses are common, this goodness-of-fit statistic\cite{MaltoniSchwetz03} follows a $\chi^2$ distribution with $7-2=5$ degrees of freedom, indicating no tension ($p\simeq0.6$, $Z_l\simeq-0.3$).
With the Galactic plane unmasked in \G, the fit gives similar $69.7^{+0.5}_{-0.7}$ and $74.2^{+0.9}_{-0.5}\GeV$, with the same goodness-of-fit statistic.

As in the nominal stacking analysis, we impose no relation among the nine cross sections, but do assume them identical in each data set up to its ignorance factor: $D_{\textrm{S}}$ for the clusters (\SMW\ converted from $D_{\textrm{X}}$) and $D$ for the GC.
The ten parameters, \eg the nine loss-corrected $\overline{\sigma v}_{p,\gamma\varphi}/D_{\textrm{S}}$ and the ratio $D_{\textrm{S}}/D$, are fitted at the refitted masses to the nine lines measured in each of \SAll, \SMW, and the plane-masked \G.

Overall, the fit is found to be good ($\chi^2\simeq13.0$ for 17 degrees of freedom).
Adding \G\ to the clusters raises $\chi^2$ by only $4.6$ for eight additional degrees of freedom, so the GC and clusters are consistent with common cross sections.
The fitted
$10^3D_{\textrm{S}}/D\simeq3.1_{-2.4}^{+2.8}$
agrees with that inferred from the $\gamma\gamma$ channel of $T_{72}$ (in \S\ref{subsec:sigma}).

\begin{table*}[tp]
\centering
\caption{The nine lines of the two-species model at the masses refitted with the GC.}
\label{tab:modelfit}
\setlength{\tabcolsep}{2.8pt}\setlength{\aboverulesep}{0pt}\setlength{\belowrulesep}{0pt}\setlength{\extrarowheight}{0.5ex}%
\begin{tabular}{l l c | c c c c c | c c c | c c c}
\toprule
Triad & Line & $\epsilon$ & \multicolumn{5}{c|}{$Z_l$} & \multicolumn{3}{c|}{$\overline{\sigma v}_{p,\gamma\varphi}$ (cm$^3\se^{-1}$)} & \multicolumn{3}{c}{Cross-section ratio}\\
$\overline{m}_\chi c^2$ & & (GeV) & \SAll & \SMW & \SJ & \SCT$^\S$ & \G\ & \SJ$^*$ {\footnotesize($10^{-19}D_{\textrm{S}}$)} & \G\ {\footnotesize($10^{-21}D$)} & \SJ$^*$+\G\ {\footnotesize($10^{-19}D_{\textrm{S}}$)} & \SJ$^*$ & \G\ & \SJ$^*$+\G\ \\
\midrule
\multirow{3}{*}{\shortstack[l]{$\chi_1\chi_1$\\$69.7^{+0.5}_{-0.6}$}} & $\gamma\gamma$ & $69.7^{+0.5}_{-0.6}$ & $3.5$ & $1.7$ & $3.7$ & $\lesssim0.2$ & $0.5$ & $3.1\pm0.9$ & $0.3\pm0.7$ & $2.8\pm0.8$ & \multirow{3}{*}{$1.8^{+\infty}_{-1.3}$} & \multirow{3}{*}{$0.5^{+6.2}_{-0.8}$} & \multirow{3}{*}{$1.4^{+8.2}_{-1.0}$} \\
  & $\gamma Z$ & $39.9^{+0.7}_{-0.9}$ & $0.3$ & $1.2$ & $1.1$ & $1.7^\dagger$ & $0.9$ & $1.7\pm2.9$ & $2.2\pm2.4$ & $2.4\pm2.7$ & & & \\
 & $\gamma h$ & $13.5^{+0.9}_{-1.1}$ & $1.9$ & $-0.6$ & $0.9$ & $\lesssim0.2$ & $0.0$ & $2.9\pm4.7$ & $0.2\pm4.3$ & $2.6\pm4.5$ & & & \\
\midrule
\multirow{3}{*}{\shortstack[l]{$\chi_1\chi_2$\\$72.0^{+0.3}_{-0.2}$}} & $\gamma\gamma$ & $72.0^{+0.3}_{-0.2}$ & $2.8$ & $2.1$ & $3.5$ & $\lesssim0.2$ & $0.9$ & $2.8\pm0.9$ & $0.6\pm0.7$ & $2.7\pm0.8$ & \multirow{3}{*}{$\boldsymbol{1}$} & \multirow{3}{*}{$\boldsymbol{1}$} & \multirow{3}{*}{$\boldsymbol{1}$} \\
  & $\gamma Z$ & $43.1^{+0.4}_{-0.3}$ & $0.9$ & $1.5$ & $1.7$ & $5.4$ & $1.1$ & $3.4\pm2.9$ & $2.5\pm2.4$ & $4.0\pm2.7$ & & & \\
 & $\gamma h$ & $17.5^{+0.5}_{-0.4}$ & $0.1$ & $1.3$ & $1.0$ & $0.6$ & $1.4$ & $3.5\pm4.0$ & $5.2\pm3.8$ & $4.7\pm3.8$ & & & \\
\midrule
\multirow{3}{*}{\shortstack[l]{$\chi_2\chi_2$\\$74.2^{+0.7}_{-0.5}$}} & $\gamma\gamma$ & $74.2^{+0.7}_{-0.5}$ & $2.2$ & $1.6$ & $2.7$ & $\lesssim0.2$ & $1.3$ & $2.2\pm0.9$ & $1.0\pm0.7$ & $2.3\pm0.9$ & \multirow{3}{*}{$1.0^{+\infty}_{-0.9}$} & \multirow{3}{*}{$0.0^{+3.3}_{-0.9}$} & \multirow{3}{*}{$0.7^{+5.0}_{-0.7}$} \\
  & $\gamma Z$ & $46.2^{+1.0}_{-0.7}$ & $0.2$ & $0.8$ & $0.7$ & $2.9^\dagger$ & $-0.1$ & $1.0\pm2.8$ & $-0.2\pm2.5$ & $0.8\pm2.7$ & & & \\
 & $\gamma h$ & $21.4^{+1.2}_{-0.8}$ & $1.2$ & $1.0$ & $1.6$ & $\lesssim0.2$ & $-0.4$ & $5.3\pm3.6$ & $-1.5\pm3.6$ & $4.4\pm3.4$ & & & \\
\midrule
\multirow{3}{*}{\shortstack[l]{Like-\\channel\\\,\\sum}} & $\gamma\gamma$ & --- & $3.7$ & $1.4$ & $3.6$ & --- & $1.3$ & $3.0\pm0.8$ & $1.1\pm0.8$ & $3.0\pm0.8$ & $\boldsymbol{1}$ & $\boldsymbol{1}$ & $\boldsymbol{1}$ \\
 & $\gamma Z$ & --- & $1.6$ & $1.0$ & $1.8$ & --- & $0.7$ & $3.7\pm2.8$ & $2.1\pm3.0$ & $4.0\pm2.7$ & $1.3^{+1.1}_{-0.9}$ & $1.9^{+5.0}_{-3.1}$ & $1.3^{+1.0}_{-0.9}$ \\
 & $\gamma h$ & --- & $3.0$ & $0.7$ & $2.6$ & --- & $0.9$ & $15.6\pm6.5$ & $7.2\pm8.1$ & $16.1\pm6.3$ & $5.3^{+3.0}_{-2.2}$ & $6.4^{+21.8}_{-7.4}$ & $5.3^{+2.8}_{-2.1}$ \\
\bottomrule
\end{tabular}
\TblNote{
Two-species model for clusters and plane-masked \G.
Single lines: matched filters, so like-channel lines of different triads share photons (so their $Z_l$ and cross sections should not be summed).
Like-channel sums, triad strengths and ratios: all nine lines fitted jointly, each photon counted once. Cross sections are loss-corrected. Fixed normalizations are in {\bf boldface}.\\
$^\S$Square root of the test statistic read off the published spectrum\cite{FanEtAl26}.\\
$^\dagger$On the flank of the $L_{43}$ peak, so not independent of $L_{43}$.\\
$^*$Clusters: inverse-variance mean of \SAll\ and \SMW\ (inverse covariance for like-channel sums and triad strengths). \\
}
\end{table*}

The fit and Table~\ref{tab:modelfit} follow the nominal conventions of the stacking analysis.
Alternative fits give consistent results.
Correcting for selection (see \S\ref{subsec:modelratios}), using the covariance of \G\ before or after detrending, using the plane-unmasked \G, adopting the masses of the stacking analysis instead of the refitted ones, or fitting the \SMW\ conversion factor, all give $\chi^2\simeq10.6$--$16.2$ for 16--17 degrees of freedom, with \G\ adding $4.1$--$7.3$ for its eight.
Requiring nonnegative cross sections, in the nominal fit or any of these, gives $\chi^2\simeq12.3$--$17.9$, with \G\ adding $4.4$--$8.5$.
Fitting the \SMW\ conversion factor lowers $\chi^2$ by only $2.4$ ($2.1$ with nonnegative cross sections) for the one added parameter.

\subsection{Channel ratios and triad strengths}
\label{subsec:modelratios}

Triad-row $Z_l$ and $\overline{\sigma v}_p$ in Table~\ref{tab:modelfit} are inferred from matched triad filters, so channels overlapping (within the IRF) their counterparts in different triads share photons.
Jointly fitting the summed contributions of all nine lines counts each photon once, but leaves such overlapping lines poorly constrained individually.
Co-adding a triad channel with its counterparts in the other two triads (Table~\ref{tab:modelfit}, like-channel sums in the bottom three rows) mitigates such line blending while collecting better statistics.
The ratios (bottom-right block) of the three like-channel cross-section sums then provide a rough averaged measure of the channel branching ratios.

The GC nominally gives like-channel sums in ratios $\gamma\gamma:\gamma Z:\gamma h = 1:1.9_{-3.1}^{+5.0}:6.4_{-7.4}^{+21.8}$, which are noisy owing to the weak signal but consistent with the $\gamma\gamma<\gamma Z<\gamma h$ hierarchy indicated by \SCW.
The ratios $1:1.3_{-0.9}^{+1.0}:5.3_{-2.1}^{+2.8}$ for clusters and GC combined at the fitted $D_{\textrm{S}}/D$ are almost identical to those of the clusters alone.
This similarity is due not only to the weakness of \G, but also to the agreement of the GC and cluster ratios; imposing the latter on \G\ raises its $\chi^2$ by less than $0.1$ (for two degrees of freedom).

Summing instead the cross sections of the three channels within a triad quantifies its strength.
More than half of such a triad strength is attributed to the well-separated $\gamma h$ lines, thus limiting its sensitivity to line blending.
For clusters and GC combined (Table~\ref{tab:modelfit}, right column), the intermediate-triad strength is $1.0_{-0.8}^{+2.5}$ times the mean of the outer ones, consistent both with $1:1:1$ equal-strength triads and with the $1:2:1$ ratio expected for equal cross sections of two equal-abundance species.
Indeed, imposing either scenario raises $\chi^2$ by only $0.7$ or $1.0$ for two degrees of freedom, so the present data do not distinguish them.
Requiring the same $\gamma\gamma:\gamma Z:\gamma h$ cross-section ratios in the three triads, \G\ alone favors $1:2:1$ over $1:1:1$, by $Z_g\simeq1.6$.

Cross sections measured from a detected excess may be biased upward by the noise that helped the detection.
As the cluster lines were approximately detected through the summed $Z_l$ of the eighteen lines of \SAll\ and \SMW, we refit the clusters and GC conditioned on this sum, \ie using the $Z_l$ of each cluster line minus its sum-dependent part.
The like-channel sums, instead of decreasing as an upward bias would imply, then rise slightly within their (now larger) uncertainties.
The ratios of these sums change little, becoming $1:1.7_{-1.1}^{+0.9}:5.6_{-2.0}^{+2.3}$.
Hence, we find no sign of selection bias in the cluster like-channel sums or their ratios.
The GC lines were sought at masses found by the clusters, so GC noise did not aid their detection.
The ratios of GC like-channel sums, which agree with those of clusters, are thus free of such a selection bias.

\section{Summary and discussion}
\label{sec:summary}

Following galaxy-cluster evidence for a leading $72\GeV$ triad \cite{Keshet26Corr}, found within a nonad of cross-annihilating $70$ and $74\GeV$ WIMPs\cite{Keshet26Corr, Keshet26Stack} and harboring the strong $43\GeV$ line reported in three nearby clusters\cite{FanEtAl26}, we search for the corresponding signal in the GC.
A nominal $6\smash{\dgrdot}4$ disk \G\ is chosen, balancing sufficient data away from point sources, sufficient sky controls, and minimal Galactic disk and nearby cluster contamination.

The a priori-fixed $72.1\GeV$ triad $T_{72}$ shows a $2.3\sigma$ excess in \G.
The $N_{72}$ nonad harboring it as its intermediate triad reaches $1.9\sigma$, and the a priori \SJ\ nonad reaches $1.4\sigma$ (see Table \ref{tab:overview}).
The three channels of $T_{72}$ contribute comparably: its $\gamma Z$ channel ($L_{43}$) reaches $0.9\sigma$, and its $\gamma\gamma$ and $\gamma h$ channels ($C_{72}$) $2.1\sigma$.
The nominal plane-unmasked \G\ analysis is conservative.
With the Galactic-plane mask used by previous line searches, the $Z_g$ of $T_{72}$, $N_{72}$ and the \SJ\ nonad slightly increase (to $2.4\sigma$, $2.0\sigma$, and $1.5\sigma$).
Longer GPR scales and wider matched filters mostly strengthen the signal, up to $2.7\sigma$ for $T_{72}$ and $2.4\sigma$ for $N_{72}$ at the masses of \G, other pipeline variations change it little,
and masking cataloged sources or the central region weakens it only as expected for the nominal halo from the photons removed
(\S\ref{subsec:robustness}).
The analysis corrects only cross sections for the detrending loss of a real signal (\S\ref{subsec:nulls}); had we compensated for the signal lost, using the median loss of the mocks, the nominal $T_{72}$ and \SJ\ nonad of \G\ would strengthen to $\sim2.9\sigma$ and $\sim2.2\sigma$.

These results suggest a GC counterpart of the same WIMP signature found earlier and independently in clusters.
Combined with the independent joint correlation and stacking cluster results, $T_{72}$, the \SJ\ nonad and $N_{72}$ reach $4.4\sigma$, $4.6\sigma$ and (at the \SJ\ masses) $4.6\sigma$.
Fisher-combining also the $43.2\GeV$ line of \SCT, these features reach $5.9\sigma$, $6.1\sigma$ and $6.1\sigma$ ($5.0$--$5.2\sigma$ with \SCTb; Table~\ref{tab:overview}).
These agreements are insensitive to the absolute energy scale of the LAT, and persist within its systematic uncertainty range \cite{Keshet26Stack}.

Even without a priori masses, the GC spectrum points to the same WIMP masses as the clusters.
The leading $71.4_{-0.4}^{+0.9}\GeV$ triad of \G\ agrees with $T_{72}$.
Moreover, the GC and the stacked clusters independently show the same three strongest blind triads, consistent with a nonad (Figs.~\ref{fig:triadscan} and~\ref{fig:scans}).
With the Galactic plane masked, the strongest blind triad overlaps the mass of $T_{72}$
in every disk from $1\smash{\dgrdot}6$ to $23\smash{\dgrdot}5$, and lies at $72.0\GeV$ in \G\ itself (Fig.~\ref{fig:profile}, bottom panel).
The strongest blind nonad of \G\ is consistent with the fixed \SJ\ nonad
and with the blind nonads of \SAll\ and \SJ;
$N_{72}$ indicates the same $\{70.6, 73.5\}\GeV$ masses, near the \SJ\ nonad, in every plane-masked nested disk from $1\smash{\dgrdot}1$ to $12\smash{\dgrdot}8$ (Fig.~\ref{fig:profileN}, bottom panel).
In contrast, the neutral control (anticenter disk; Fig.~\ref{fig:scans}) and the wide-sky spectrum (\S\ref{subsec:robustness}) show no features;
the latter limits wide-sky artifacts to $<18\%$ of the GC excess ($95\%$ confidence).

Control regions away from the GC region corroborate and strengthen the GC excess.
None of the 28 equal-photon controls tiling the rest of the sky, 15 of them in the Galactic plane, reaches the $T_{72}$ of \G, which stands $2.7$ control standard deviations above their mean (Fig.~\ref{fig:ctrl64}); none reaches its $C_{72}$, either (Student's $t$-test: $2.1\sigma$).
This comparison does not rely on a noise model, as the controls are real sky regions of equal photon count, observed and processed as \G.
The $2.5\sigma$ of this comparison (Student's $t$-test) therefore holds against any systematics these regions share with \G, not only against noise.
The controls show no sign of systematics beyond the
noise: they scatter $0.88$ times their own null standard deviation (Appendix~\ref{app:ctrl}), and the above significance
slightly exceeds the Monte Carlo $2.3\sigma$.

The excess is specific to both the GC and the predicted lines.
The excess fades as \G\ moves off the GC, approximately following NFW expectations (Fig.~\ref{fig:ctrl64}, top left).
While \G\ shows the strongest $T_{72}$ signal among its controls, it is ordinary away from those specific channels: near average, ranging from $(-1.9)$ to $1.3$ standard deviations of the controls above their mean over the 205 triad masses whose lines avoid those of $T_{72}$, and from $(-2.6)$ to $2.0$ over the 1322 such lines.
Averaged over these masses (lines), \G\ is exceeded by 10 (or 20) of the 28 nominal controls in Fig.~\ref{fig:offT64} (Fig.~\ref{fig:offL64}).
The control test also holds in other designs: with all cataloged sources masked, none of the 30 controls formed alike reaches the $T_{72}$ of the respective
\G, and the $3\smash{\dgrdot}2$ GC disk exceeds 63 of its 64 controls ($Z_g\simeq2.2$; Fig.~\ref{fig:ctrl32}).

\subsection{Evidence for WIMP lines from the GC}
\label{subsec:evidence}

Multiple lines of evidence support the GC excess being a counterpart of the cluster WIMP signal, disfavoring instrumental, foreground and pipeline artifacts.
In particular, the GC excess:
\begin{enumerate}[label=\arabic*., nosep, wide=0pt, itemsep=3pt, topsep=3pt]
\item Lies at the energies indicated by the cluster analyses, both at the a priori masses
and in blind scans (Figs.~\ref{fig:spectra}--\ref{fig:scans}).
\item Independently presents the same nonad structure of the clusters, sharing their three strongest blind triads and their blind nonad, with $N_{72}$ exceeding its expectation from $T_{72}$ alone (Figs.~\ref{fig:triadscan}, \ref{fig:scans} and~\ref{fig:profileN}).
\item Is found only in the GC and not elsewhere (in neither the anticenter disk, the \G\ controls tiling the sky, nor the wide-sky sum; Figs.~\ref{fig:scans}, \ref{fig:ctrl64} and~\ref{fig:ctrl32}), although the GC is not special away from the a priori energies (Figs.~\ref{fig:offT64} and~\ref{fig:offL64}).
\item Is retroactively seen in previous GC \emph{Fermi}-LAT line searches, as local excess emission near the same lines, yet consistent with previous upper limits (\S\ref{subsec:previous}; Fig.~\ref{fig:forest}).
\item Follows the expected profile (NFW, consistent with position-angle symmetry) in separate tests, including the distribution of concentric annuli and disks (Figs.~\ref{fig:profile} and~\ref{fig:profileN}) and scans of the sky (Figs.~\ref{fig:ctrl64} and \ref{fig:ctrl32}), disfavoring both steeper (by $3.1\sigma$) and cored ($>5\sigma$) halos; best gNFW fit: $\alpha\simeq1.10_{-0.13}^{+0.05}$.
\item Responds as expected to masks: persists with all point sources masked, and strengthens with the Galactic plane masked,
which also yields more precise agreement with the WIMP masses in clusters
(Table~\ref{tab:overview}; Figs.~\ref{fig:profile} and \ref{fig:profileN}).
\item Draws comparably on the three channels of its main $T_{72}$ feature:
the $\gamma Z$ channel ($L_{43}$, strong in local clusters) at $0.9\sigma$ and its $\gamma\gamma$ and $\gamma h$ companions at $2.1\sigma$ (Table~\ref{tab:overview}).
\item Implies consistent cross sections in different regions, including \G, smaller ($3\smash{\dgrdot}2$) and larger ($12\smash{\dgrdot}8$) primary disks, and disjoint annuli over a wide, $0\smash{\dgrdot}4$--$25\dgr$ range of scales (\S\ref{subsec:sigma}; Figs.~\ref{fig:forest} and~\ref{fig:profile}).
\item Indicates channel cross-section ratios $\gamma\gamma<\gamma Z<\gamma h$ consistent with those of the clusters (Table~\ref{tab:modelfit}; \S\ref{subsec:modelratios}; no indication of selection bias).
\item Is robust against different ROI choices (Fig.~\ref{fig:profile}), central exclusions, source masks and pipeline variations (\S\ref{subsec:robustness}), and channel weights (Appendix~\ref{app:weights}).
\end{enumerate}

The main caveats we identify:
\begin{enumerate}[label=\arabic*., nosep, wide=0pt, itemsep=3pt, topsep=3pt]
\item The excess is weak, with $T_{72}$ nominally at $2.3\sigma$ ($2.4\sigma$ with the plane mask, up to $2.7\sigma$ in pipeline variations, and $\sim2.9\sigma$ had we compensated for detrending losses in the nominal \G) against noise and $2.5\sigma$ against sky systematics.
The significance of a real signal should grow as the square root of the exposure, to be tested with future observations.
\item The GC signal is $\sim10^{2\text{--}3}$ times fainter than extrapolated from the cluster signals under nominal assumptions with $\beta^2$ scaling.
Such a bright $p$-wave signal was already ruled out earlier based on the ambient spectrum \cite{Keshet26Corr} and previous searches\cite{FosterEtAl23}; a steeper velocity dependence or a different DM distribution could account for it (see \S\ref{subsec:sumsigma}).
\item Some of our consistency tests show mild tensions, but each lies individually below two standard deviations even before accounting for multiple trials.
    In the largest deviation, $T_{72}\simeq0.5$
of the northern half of \G\ is weaker than $2.3$ in its southern counterpart, $1.4$ null standard deviations below and $1.7$ above their expected $T_{72}\simeq1.3$ (multiple-trial uncorrected; see \S\ref{subsec:robustness}).
\end{enumerate}

\subsection{Properties of the triad excess}
\label{subsec:sumprops}

Fitted jointly to the clusters and the plane-masked GC, the masses
of the two-species WIMP model become $69.7^{+0.5}_{-0.6}$ and $74.2^{+0.7}_{-0.5}\GeV$, well within the cluster model\cite{Keshet26Stack} intervals, with no tension between GC and cluster data.
Nine cross sections common to the GC and the clusters up to one overall normalization factor all fit \SAll, \SMW, and the plane-masked \G\ ($\chi^2\simeq13.0$ for 17 degrees of freedom, \G\ adding only $4.6$ for its eight).
The like-channel sums over triads are in ratios $\gamma\gamma:\gamma Z:\gamma h=1:1.3_{-0.9}^{+1.0}:5.3_{-2.1}^{+2.8}$ for clusters and GC combined; the cluster ratios agree with those of the GC alone (\S\ref{sec:model}).

The radial profiles of the excess follow the expectation for annihilation in a Galactic NFW halo (Fig.~\ref{fig:profile}).
The triad excess is locally noticeable from $\psi\simeq0\smash{\dgrdot}4$ to $\sim6^\circ$ and then drops sharply.
The disk excess thus rises with radius to $\psi\simeq4^\circ$ and remains level to $\sim10^\circ$ before declining slowly.
Masking the Galactic plane strengthens the excess and keeps it visible at large radii, consistent with an annihilation signal.
With this mask, the $T_{72}$ of disks plateaus at $Z_l\simeq1.4$--$1.9$ for radii of $3\dgr$--$10^\circ$.
The nonad $N_{72}$ follows a similar radial profile (Fig.~\ref{fig:profileN}),
exceeding within \G\ its expectation from $T_{72}$ alone.

Five of the seven concentric sections of \G\ are positive, and excluding the central $0\smash{\dgrdot}8$ or $1\smash{\dgrdot}6$ leaves $T_{72}\simeq1.7$, above the nominal-halo expectation, so the central degrees do not carry too much of the excess (\S\ref{subsec:robustness}).
The disjoint annuli within \G\ give cross sections consistent with each other, and the two outside it jointly fall only $0.1$ standard deviations below \G\ (Fig.~\ref{fig:profile}, third panel).

In the nine plane-masked disjoint regions (see Fig.~\ref{fig:profile}), the nominal NFW halo normalized to the plane-masked \G\ fits $T_{72}$ ($\chi^2\simeq6.3$ for nine degrees of freedom), and a gNFW halo fits best at an inner slope $\alpha\simeq1.1$, only $\Delta\chi^2\simeq0.6$ lower.
The $\psi^{-1.6}$ profile inferred from the steep end of the GeV excess and the cored Burkert halo are disfavored relative to NFW by $3.1\sigma$ and $>5\sigma$ (\S\ref{subsec:profile}).
The 168 plane-masked offset disks likewise fit NFW ($\chi^2\simeq100$, against $107\pm12$ from noise) and favor it over these profiles by $2.4\sigma$ and $>5\sigma$ (\S\ref{subsec:controls}).
If the true brightness of \G\ were one standard deviation below the measured one, NFW would still be favored over both, the cored halo by $>5\sigma$ in both tests.

Earlier GC line searches found no significant line\cite{AckermannEtAl15Lines,FosterEtAl23,DelaTorreLuqueEtAl24,GilibertiEtAl25}, but do show local excess emission near the lines of $T_{72}$ (\S\ref{subsec:previous}).
In a 14-year search \cite{FosterEtAl23}, a $\sim71\GeV$ excess appears in all variants and is the strongest feature without a plane mask.
Three of the five $Z_l>1.5$ excess lines of that search below $100\GeV$ overlap the lines of our strongest blind triad.
At the a priori energies of $T_{72}$, the line fits of that search within $3^\circ$ of the GC are all positive, combining to $T_{72}\simeq1.2$.
That search attributed the $\sim71\GeV$ excess to the Galactic plane, as the excess weakened with its plane mask, whereas $T_{72}$ strengthens with ours and exceeds all 15 plane controls.
A preliminary 15.4-year search likewise shows a local excess near the $\gamma Z$ line of $T_{72}$.
Statistical effects readily account for the modest differences between their results and ours.

The $Z$ and $h$ bosons produced with the $\gamma Z$ and $\gamma h$ photons decay, yielding a continuum whose normalization follows from the measured line intensities.
This continuum constitutes only $(1.5\pm0.9)\%$ of the GeV excess\cite{CaloreEtAl15} in \G\ at $2\GeV$ and $(1.9\pm1.1)\%$ at $10\GeV$, so the triad contributes negligibly to the GeV excess.

\subsection{Cross sections and velocity dependence}
\label{subsec:sumsigma}

For the nominal halo and $\beta^2$ scaling, the $\gamma\gamma$ channel of $T_{72}$ gives a loss-corrected intrinsic cross section $\Sigma_0\equiv\overline{\sigma v}_{p,\gamma\gamma}/D=(6.5\pm7.0)\times10^{-22}\cm^3\se^{-1}$, consistent among
similar GC disks
and the disjoint annuli,
spanning a factor of $\sim15$ across cuspy halo variants.
This cross section is much smaller than found in clusters, if the same ignorance factor $D$ is assumed.

The ignorance factors are defined as unity for a single Majorana species that smoothly traces either the soft X-ray intracluster gas ($D_{\textrm{X}}$), or the nominal NFW profiles of the cluster total mass ($D_{\textrm{S}}$), or the Galactic NFW halo ($D$).
While different cluster estimates give comparable factors, their best-fit ratios to the GC factor are only $D_{\textrm{X}}/D\simeq(0.6$--$2.9)\times10^{-3}$ and $D_{\textrm{S}}/D\simeq(2.4$--$3.5)\times10^{-3}$, depending on the cluster estimate (\S\ref{subsec:sigma}).
Under $\beta^2$ scaling, the GC signal is thus $D/D_{\textrm{X}}$ or $D/D_{\textrm{S}}\sim10^{2\text{--}3}$ times fainter than the clusters predict, consistent with previous upper limits based on the ambient spectrum \cite{Keshet26Corr} or line searches (Fig.~\ref{fig:forest}).

Hence, either the clusters hold more concentrated DM than these normalizations assume,
or the Galaxy holds less DM in its center, or annihilation depends more steeply on velocity.
A less concentrated inner Galactic halo could raise $\Sigma_0$ only up to the ambient bound, by a factor of $\lesssim6$ that barely depends on the inner halo, far short of the gap.
Substructure, which boosts velocity-independent annihilation, adds little under $p$-wave or steeper scaling, as pairs in cold subhalos collide far below the cluster velocities.

A steeper velocity dependence could narrow the gap, as the DM velocity dispersion in clusters exceeds that of the Galaxy.
Under $\beta^4$ ($d$-wave) scaling, the GC value lies only $\sim10$--40 times below the cluster estimates, with the ambient bound still a factor of $\sim6$ above it.
Under $\beta^6$ ($f$-wave) scaling, the GC value agrees with the cluster estimates to within a factor of $\sim3$.
These comparisons assume a constant $150\km\se^{-1}$ dispersion in the Galaxy.

An effective cross section $\propto\beta^n$ would close the gap at $n\simeq5$--6 (for the constant Galactic dispersion), as the $f$-wave ($n=6$) estimates in Fig.~\ref{fig:forest} show.
The Jeans dispersion of the halo alone would narrow the $d$-wave gap to a factor $1$--$4$ and place the $f$-wave GC value $\sim20$--70 times above the cluster estimates, but that would ignore the dominant bulge and disk, which instead lower the GC value by a factor of $\sim2$ ($d$-wave) or $\sim3$ ($f$-wave).

For $d$-wave or a stronger velocity dependence, the $\Sigma_0$ parameterized in the cluster for $\beta^2$
would rise with cluster mass $M$, at least as $\beta^2\propto M^{2/3}$.
No such effect was identified in stacked clusters, in particular in the stacked cluster-mass tertiles\cite{Keshet26Stack},
although present data cannot rule out $\beta^4$ or $\beta^6$ scalings.
The gap could be resolved by an annihilation rate that is not a single power law, rising steeply between Galactic and cluster velocities but little among clusters,
provided that it produces similar $D_{\textrm{S}}/D$ ratios for all three triads, as the data suggest (\S\ref{subsec:modelfit}).

The above cross sections assume a single Majorana species.
For two equally abundant species of nearly equal masses and equal cross sections,
the cross-annihilation triad is twice as strong as its self-annihilation counterparts, implying $1:2:1$ triad-strength ratios.
The dominant $T_{72}$ in \G\ favors such a ratio over $1:1:1$ equal strengths (by $1.6\sigma$ if triads have the same $\gamma\gamma:\gamma Z:\gamma h$ cross-section ratios), but clusters do not; the combined data do not distinguish the two (\S\ref{subsec:modelratios}).

\acknowledgements

I thank Avi Loeb for helpful discussions.
This research received funding from the ISF (grants 2126/22 and 2736/26).

\bibliography{Virial}

\appendix

\section{Triad channel-weight tests}
\label{app:weights}

Nominally, a triad sums its three channel $Z_l$ with equal weights.
To test this choice, we try four alternative weightings: equal channel brightness, stacking-analysis fits to \SAll\ and to \SAll\ and \SMW\ jointly, and the channel ratios of $T_{72}$ in \SCW.
The three $T_{72}$ channels of \G\ fit all four well ($\chi^2\simeq0.06$--$0.30$ for two degrees of freedom), each weighting giving the same $Z_l\simeq1.8$ ($2.3\sigma$) as the nominal weights.
Choosing the most significant of these five weightings gives a multiple-trial-corrected $2.2\sigma$.

\section{Halo models}
\label{app:halos}

Halo density profiles considered include NFW, Einasto, contracted gNFW\cite{CaloreEtAl15, DaylanEtAl16} (inner slope 1.25) and cored Burkert\cite{Burkert95}, all normalized to $0.4\GeV\cm^{-3}$ DM energy density\cite{CatenaUllio10} $8.5\kpc$ from the GC.
We adopt $20\kpc$ scale radii\cite{AckermannEtAl15Lines} for the NFW, Einasto (shape parameter 0.17) and gNFW profiles, and a $9\kpc$ core\cite{NestiSalucci13} for the Burkert profile.

The line-of-sight velocity dispersion is assumed either $150\km\se^{-1}$, or in isotropic Jeans equilibrium in the potential of the halo alone, or in that of the halo, a $1.5\times10^{10}M_\odot$ bulge (Hernquist\cite{Hernquist90} profile of $0.7\kpc$ scale), and a thin $5\times10^{10}M_\odot$ exponential disk ($3\kpc$ scale length, spherically averaged in the Jeans equation).

Each modeled signal is convolved with the LAT PSF of the event class, averaged over event types and inclinations with effective-area weights.

\section{The $N_{72}$ nonad vs. radius}
\label{app:profileN}

\begin{figure}[tp]
\centering
\ProfilePanel{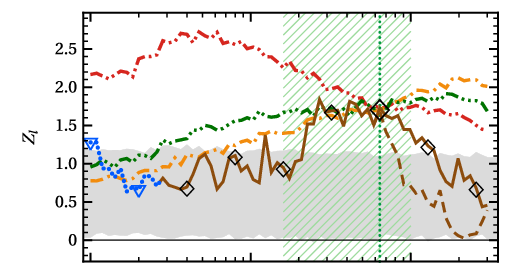}{Disks}\\
\vspace{-0.11cm}
\ProfilePanel{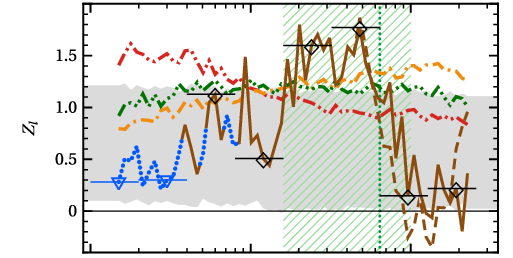}{\shortstack{\,\\Annuli}}\\
\vspace{-0.11cm}
\ProfilePanel{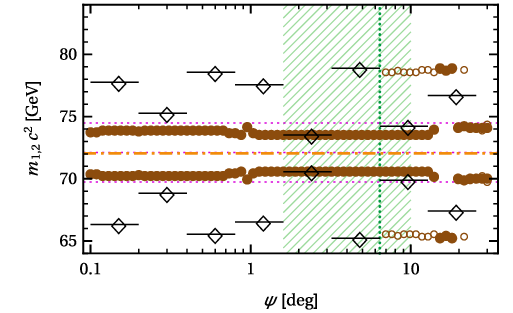}{\vspace{-1cm}\shortstack{Annuli\\ {\scriptsize $+$disks}}}
\vspace{-0.5cm}
\caption{
    Same as Fig.~\ref{fig:profile}, but for $N_{72}$ instead of $T_{72}$.
    While $\{70.6, 73.5\}\GeV$ nonads of many nested disks lie just above the $m_2>1.04\,m_1$ limit, they are local maxima of scans reaching $m_2=1.02\,m_1$.
}%
\label{fig:profileN}
\end{figure}

Figure~\ref{fig:profileN} shows the nonad $N_{72}$ (\S\ref{subsec:fixedmass}) and its masses in the disks and annuli of Fig.~\ref{fig:profile}.
The expected $N_{72}$ curves are taken for simplicity as what the nonad filter would measure from only one $72.1\GeV$ triad of equal channel brightness, normalized to the $N_{72}$ of the plane-masked \G.

\section{Control region tests}
\label{app:ctrl}

\begin{figure*}[tp]
\centering
\includegraphics{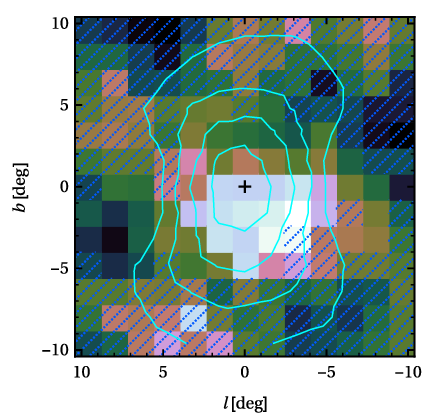}\hfill\includegraphics{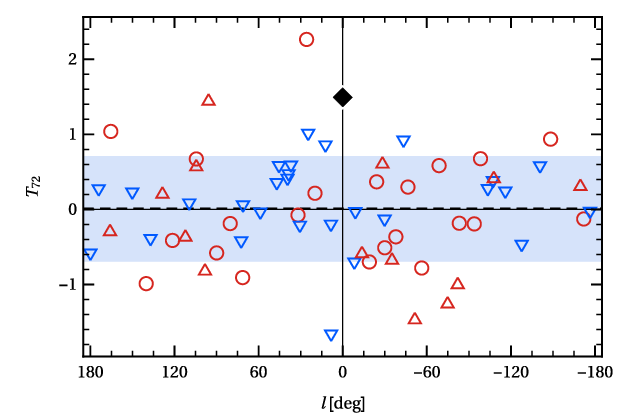}\\[2pt]
\includegraphics[width=\textwidth]{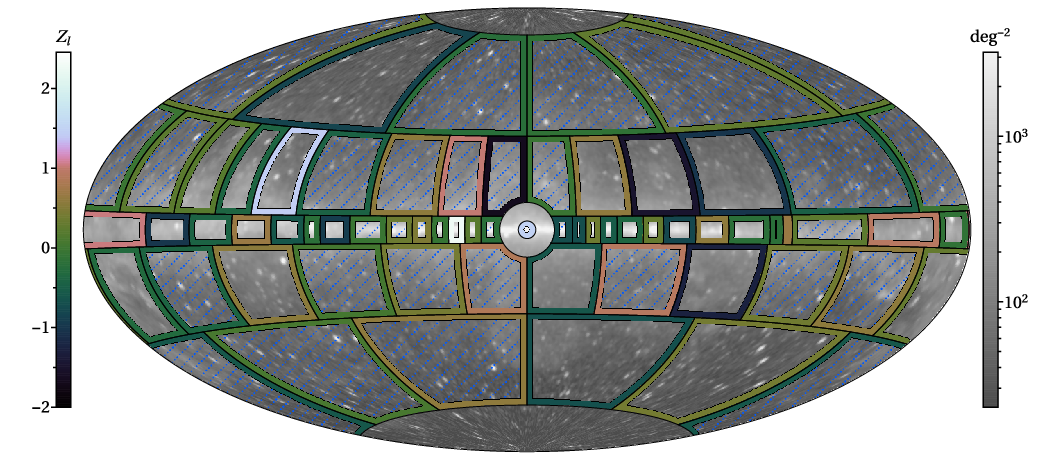}%
\caption{Same as Fig.~\ref{fig:ctrl64}, for $R=3\smash{\dgrdot}2$: 64 control regions, 28 of them stiff.}
\label{fig:ctrl32}
\end{figure*}

Figure~\ref{fig:ctrl32} shows $T_{72}$ about the $3\smash{\dgrdot}2$ GC disk and in its 64 controls (\S\ref{subsec:controls}).
Student's $t$-test gives $2.1\sigma$ for this disk.
With 4FGL sources masked (with or without the cusp), it gives $1.5$--$1.6\sigma$ for this disk and $2.2\sigma$ for \G.
For both disks, with or without these masks, the $T_{72}$ of the controls scatters $0.86$--$0.96$ times their null standard deviation ($0.88$ for the nominal controls of \G), showing no systematics beyond noise.
In scans from $3\GeV$ of $80$ disks of radius $6\smash{\dgrdot}4$ along and beside the Galactic plane, the strongest line falls below $5\GeV$ in $10$ disks, against $6.8$ expected from noise ($Z_g \simeq 1.1$).

\section{Off-signal statistics}
\label{app:offsig}

\begin{figure*}[tp]
\centering
\includegraphics{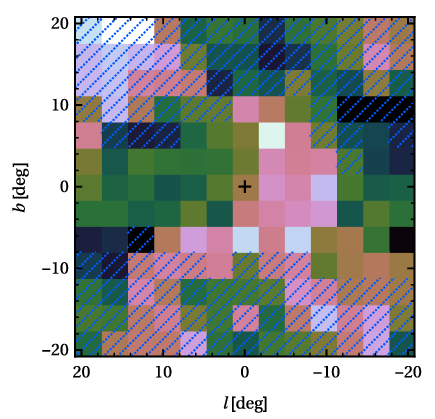}\hfill\includegraphics{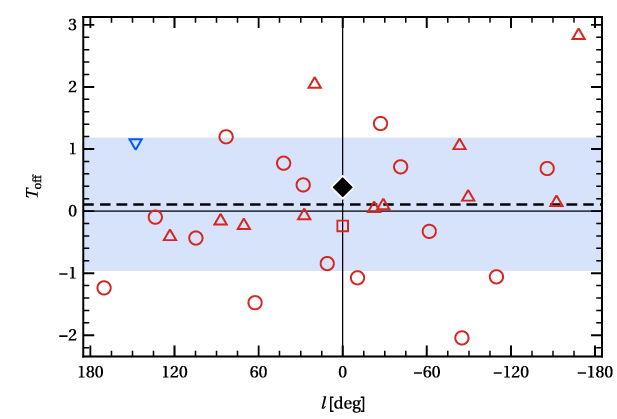}\\[2pt]
\includegraphics[width=\textwidth]{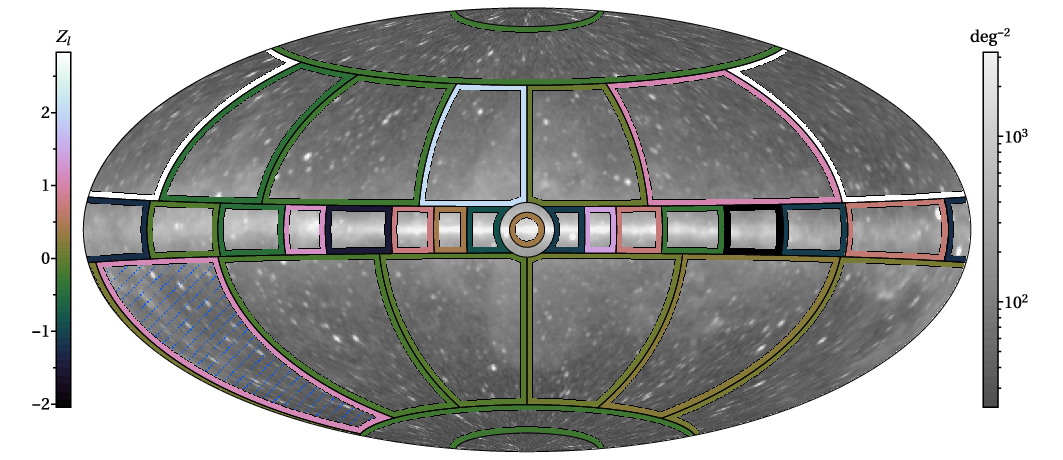}%
\caption{Same as Fig.~\ref{fig:ctrl64}, for the off-signal triad statistic $T_{\rm off}$ (\S\ref{subsec:controls}).}
\label{fig:offT64}
\end{figure*}

\begin{figure*}[tp]
\centering
\includegraphics{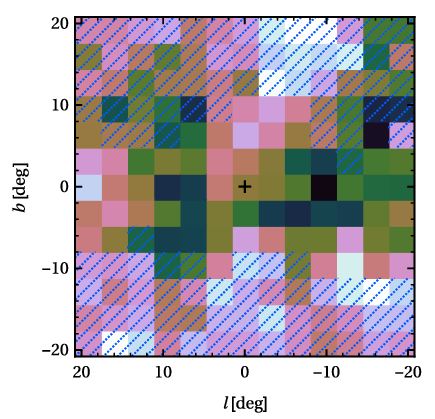}\hfill\includegraphics{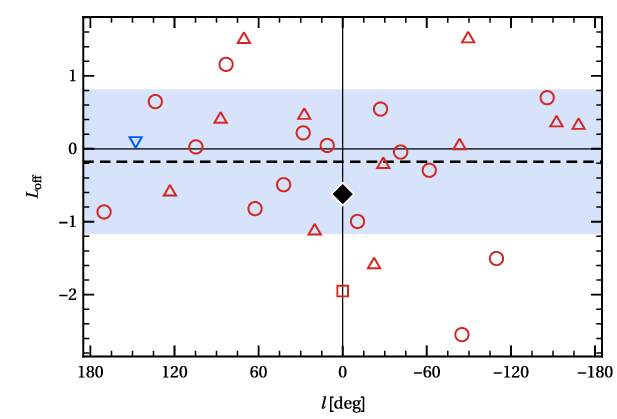}\\[2pt]
\includegraphics[width=\textwidth]{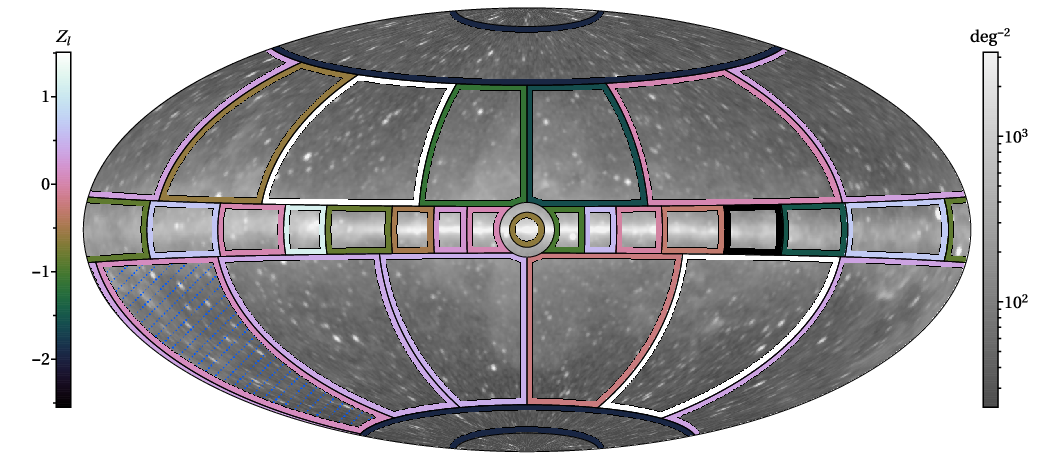}%
\caption{Same as Fig.~\ref{fig:ctrl64}, for the off-signal line statistic $L_{\rm off}$ (\S\ref{subsec:controls}).}
\label{fig:offL64}
\end{figure*}

Figures~\ref{fig:offT64} and~\ref{fig:offL64} show the off-signal statistics $T_{\rm off}$ and $L_{\rm off}$ (\S\ref{subsec:controls}) in the layout of Fig.~\ref{fig:ctrl64}.
Each is the mean $Z_l$ of its features, divided by its null standard deviation.
Like \G, the $3\smash{\dgrdot}2$ disk is ordinary: 18 and 12 of its 64 controls reach its $T_{\rm off}$ and $L_{\rm off}$ ($Z_g\simeq0.6$ and 0.9).

\section{Loss factors}
\label{app:injection}

The loss factor $\mathcal{F}_i$ of each channel $i$ of $T_{72}$ (as in the stacking analysis\cite{Keshet26Stack}) is the ratio of the line brightness that the filter measures to the true one, for a triad of equal channel brightness at the fixed mass.
Detrending sets $\mathcal{F}_i=\{0.83, 0.77, 0.88\}$ for the $\{\gamma\gamma, \gamma Z, \gamma h\}$ channels in \G, and nearly the same in the $3\smash{\dgrdot}2$ disk.
As a test, such a triad injected into the data of \G\ at $Z_l=5$ and detrended anew raises the loss-corrected $\Sigma_0$ by $0.96\pm0.01$ of its true value (pooled over several halo models), and the two-species model is recovered to within 5\%.

The significance losses of \S\ref{subsec:nulls} rest, as in the stacking analysis, on the median loss of (here 1000) mocks.
Each mock is a null realization of \G\ with a signal injected at an undetrended $Z_l$ drawn uniformly in 2--6, and measured after detrending.
The compensated significance of \S\ref{sec:summary} corrects $Z_l$ for the median loss and is calibrated by $10^5$ undetrended Poisson realizations.

\section{Previous upper limits as radial profile}
\label{app:limits}

The $95\%$ limits shown in Fig.~\ref{fig:profile} (third panel) for each annulus are stricter than in the 30 thin annuli of the 14-year search\cite{FosterEtAl23}, as we combine those overlapping it.
The fitted $\gamma Z$ flux of the 15.4-year search\cite{GilibertiEtAl25} at $43\GeV$ (\S\ref{subsec:previous}) follows from its TS and $95\%$ limit within $3^\circ$.

\end{document}